\documentclass[a4paper,10pt]{article}
\usepackage{mathtools}
\usepackage{mathrsfs} 
\usepackage[colorlinks=true, urlcolor=blue, linkcolor=red]{hyperref}
\usepackage{soul}
\usepackage{yfonts}

\usepackage{dsfont}
\usepackage{tikz-cd}

\RequirePackage{tikz-cd}
\RequirePackage{amssymb}
\usetikzlibrary{calc}
\usetikzlibrary{decorations.pathmorphing}
\usepackage{blindtext}
\tikzset{curve/.style={settings={#1},to path={(\tikztostart)
    .. controls ($(\tikztostart)!\pv{pos}!(\tikztotarget)!\pv{height}!270:(\tikztotarget)$)
    and ($(\tikztostart)!1-\pv{pos}!(\tikztotarget)!\pv{height}!270:(\tikztotarget)$)
    .. (\tikztotarget)\tikztonodes}},
    settings/.code={\tikzset{quiver/.cd,#1}
        \def\pv##1{\pgfkeysvalueof{/tikz/quiver/##1}}},
    quiver/.cd,pos/.initial=0.35,height/.initial=0}
\def\ba{\begin{equation}\begin{aligned}}
\def\ea{\end{aligned}\end{equation}}
\tikzset{tail reversed/.code={\pgfsetarrowsstart{tikzcd to}}}
\tikzset{2tail/.code={\pgfsetarrowsstart{Implies[reversed]}}}
\tikzset{2tail reversed/.code={\pgfsetarrowsstart{Implies}}}
\tikzset{no body/.style={/tikz/dash pattern=on 0 off 1mm}}
\usepackage{amsmath,tikz-cd}
\usepackage[english]{babel}
\usepackage[utf8x]{inputenc}
\usepackage{blindtext}
\usepackage[T1]{fontenc}
\usepackage[T2A]{fontenc}
\usepackage[a4paper,top=1.5 cm,bottom=2cm,left=1.5cm,right=1.5cm,marginparwidth=1.75cm]{geometry}
\usepackage{amsmath, amssymb}
\usepackage{yfonts}
\newtheorem{theorem}{Theorem}[section]
\newtheorem{lemma}{Lemma}
\usepackage{mathtools}

\numberwithin{equation}{section}
\usepackage{wrapfig}
\usepackage{graphicx}
\usepackage[T1]{fontenc}
\usepackage{tikz}
\usetikzlibrary{arrows}
\usetikzlibrary{decorations.pathreplacing}
\usepackage[T2A]{fontenc}
\usepackage{color}
\usepackage{circuitikz} 
\graphicspath{{pic/}}
\definecolor{water} {rgb} {0.667, 0.855, 1}
\usepackage{pgfplots}
\usepackage{pgfplotstable}
\usetikzlibrary{circuits}
\usetikzlibrary{circuits.ee}
\usetikzlibrary{circuits.ee.IEC}
\usetikzlibrary{circuits.logic.IEC}
\usetikzlibrary{intersections}
\usepackage{tikz-cd} 
\usepackage{floatrow,graphicx,calc}
\usepackage{wrapfig}
\usepackage{yfonts}
\usepackage[natbib=true, backend = bibtex, style=numeric-comp, sorting=none,maxbibnames=99]{biblatex}
\usepackage{authblk}
\usepackage{graphicx}
\def\sl{\mathfrak{sl}}
\def\KZ{{\rm KZ}}
\def\CR{{\cal R}}

\usepackage{authblk}

\date{}

\begin{document}

\title{\bf Proof of connection between associators and 6j-symbols \\ for $\sl_2$ Lie algebra}

\author[1,2,3]{{\bf E. Lanina}\thanks{\href{mailto:lanina.en@phystech.edu}{lanina.en@phystech.edu}}}
\author[1]{{\bf A. Novokhatnii}\thanks{\href{mailto:novokhatnii.aa@phystech.edu}{novokhatnii.aa@phystech.edu}}}
\author[1,2,3]{{\bf A. Sleptsov}\thanks{\href{mailto:sleptsov@itep.ru}{sleptsov@itep.ru}}}
\author[1]{{\bf R. Stepanov}\thanks{\href{mailto:stepanov.rt@phystech.edu}{stepanov.rt@phystech.edu}}}

\vspace{5cm}

\affil[1]{Moscow Institute of Physics and Technology, 141700, Dolgoprudny, Russia}
\affil[2]{Institute for Information Transmission Problems, 127051, Moscow, Russia}
\affil[3]{NRC "Kurchatov Institute", 123182, Moscow, Russia}
\renewcommand\Affilfont{\itshape\small}

\maketitle

\vspace{-7.3cm}

\begin{center}
	\hfill MIPT/TH-36/26\\
	\hfill ITEP/TH-46/26\\
	\hfill IITP/TH-39/26
\end{center}

\vspace{4.7cm}

\begin{abstract}

Using Mimachi's results, we compute the Drinfeld associator $\Phi_\KZ$ obtained from the Knizhnik--Zamolodchikov equation for arbitrary $\sl_2$ representations. In this case, we prove the recently conjectured formula relating the rationalized Knizhnik--Zamolodchikov associator to Racah matrices: \(U_q = U \cdot \Phi^{\KZ}_\mathbb{Q}\), where $U_q$ is a quantum Racah matrix and $U$ is a classical Racah matrix.

\end{abstract}


\tableofcontents

\section{Introduction}

In this paper, basing on Mimachi work~\cite{mimachi2013connection}, we calculate the Drinfeld associator $\Phi_\KZ$ obtained from the Knizhnik--Zamolodchikov (KZ) equation for arbitrary representations of $\sl_2$ Lie algebra. In this case, we prove the formula relating the rationalized Knizhnik--Zamolodchikov associator to $6j$-symbols:
\begin{equation}\label{main}
    U_q = U \cdot \Phi^{\KZ}_\mathbb{Q}\,,
\end{equation}
conjectured in our recent paper~\cite{lanina2026connection}. Here, $U_q$ is a quantum Racah matrix and $U$ is a classical Racah matrix.

\paragraph{Drinfeld associator.} The associator was originally introduced by Drinfeld~\cite{Drinfeld1990,Drinfeld1991} in the framework of quasi-Hopf algebras while investigating the relationship between the monodromy of the Knizhnik--Zamolodchikov equation~\eqref{eq:KZ} and quantum groups.

The associator $\Phi$ defines an isomorphism between two different fusions in the tensor product of three representations, what is expressed by the relation
\begin{equation}
(\mathds{1}\otimes\Delta)\Delta(a)
=
\Phi
(\Delta\otimes\mathds{1})\Delta(a)
\Phi^{-1},
\end{equation}
where $\Delta(a)$ with $a$ being an element of an quasi-Hopf algebra is a co-product.

The associator plays important roles in different branches of theoretical and mathematical physics and mathematics. Originally, it has an implication in conformal field theory. Namely, in the 2d Wess--Zumino--Witten (WZW) model~\cite{knizhnikzamolodchikov1984}, it provides the transformation between different channels of conformal blocks. WZW conformal field theory is dual to the 3d topological Chern--Simons theory~\cite{CS}. Here, the KZ associator allows to compute Wilson loops that turn out to be quantum knot invariants~\cite{Witten}.

In the superstring theory, the associator allows to calculate corrections to scattering amplitudes. These amplitudes are expressed in terms of integrals over the positions of vertex operators on the boundary of a disk. Broedel, Schlotterer, Stieberger, and Terasoma demonstrated~\cite{broedel2014all} that the corresponding integrals can be organized into a vector satisfying a differential equation of KZ type.

The Drinfeld associator also describes transport of boundary data for Feynman integrals~\cite{HennLectures2015}. The method of differential equations is widely used in modern quantum field theory to evaluate master integrals. In a number of problems, an appropriate choice of basis brings the system of differential equations to the form of the KZ equation.

In number theory, the associator allows to derive relations among multiple zeta values, as it serves as a generating series for multiple zeta values (MZVs). For example, the duality relation implies Euler's celebrated identity $\zeta(2,1)=\zeta(3)$. A much deeper result was established by Hidekazu Furusho~\cite{furusho2011double}, who proved that Drinfeld's pentagon equation implies the generalized double shuffle relations, which encode the compatibility between the shuffle and stuffle products. The Drinfeld associator also helps to study motivic periods and Galois symmetries~\cite{brown2014motivic}.

Deformation quantization concerns the construction of an associative product on the space of functions on a Poisson manifold. Kontsevich established~\cite{kontsevich2003deformation} the existence of such a quantization through his formality theorem. The Drinfeld associator plays an essential role in Tamarkin's alternative approach~\cite{tamarkin1998another,tamarkin1998formality} to proving the formality theorem. In this context, the associator is used to construct the algebraic structures required to pass from classical Poisson geometry to an associative quantum product.

\paragraph{$6j$-symbols.} Consider three finite-dimensional irreducible representations $V_{1}$, $V_{2}$, $V_{3}$. Since the tensor product $V_{1}\otimes V_{2}\otimes V_{3}$ is associative, there is a natural isomorphism:
\begin{equation}\label{Assoc}
	(V_{1}\otimes V_{2})\otimes V_{3}\rightarrow V_{1}\otimes(V_{2}\otimes V_{3})\,.
\end{equation}
One can expand tensor products of two representations into a direct sum of irreducible components:
\begin{equation}
	V_{1}\otimes V_{2}=\bigoplus_{V_{12}} \mathcal{M}_{{12}}^{1,2}\otimes V_{{12}}\,, \quad V_{2}\otimes V_{3}=\bigoplus_{V_{23}} \mathcal{M}_{{23}}^{2,3}\otimes V_{23}\,.
\end{equation}
Here $\mathcal{M}_{{12}}^{1,2}$ and $\mathcal{M}_{{23}}^{2,3}$ are the subspaces of highest weight vectors. The dimensions of the spaces $\mathcal{M}_{{12}}^{1,2}$ and $\mathcal{M}_{{23}}^{2,3}$ are called \textit{multiplicities} of representations $V_{{12}}$ and $V_{{23}}$ respectively. 

Expand the second tensor products in~\eqref{Assoc}:
\begin{equation}
	\begin{aligned}
		(V_{1}\otimes V_{2})\otimes V_{3}&=\bigoplus_{{12},{123}} \mathcal{M}_{{12}}^{1,2}\otimes\mathcal{M}_{{123}}^{{12},3}\otimes V_{{123}}\,, \\
		V_{1}\otimes(V_{2}\otimes V_{3})&=\bigoplus_{{23},{123}} \mathcal{M}_{{123}}^{1,{23}}\otimes\mathcal{M}_{{23}}^{2,3}\otimes V_{{123}}\,.
	\end{aligned}
\end{equation}
Then, the associativity condition~\eqref{Assoc} implies the following definitions.

\textit{Racah matrix} is the map
\begin{equation}
	U\begin{bmatrix} V_1 & V_2 \\ V_3 & V_{123}
	\end{bmatrix}:\quad \bigoplus_{V_{12}} \mathcal{M}_{{12}}^{1,2}\otimes\mathcal{M}_{{123}}^{{12},3}\rightarrow \bigoplus_{V_{23}} \mathcal{M}_{{123}}^{1,{23}}\otimes\mathcal{M}_{{23}}^{2,3}\,.
\end{equation}
\textit{Racah coefficients} $U\left[\begin{array}{cc|c} V_1&V_2& V_{12} \\ V_3&V_{123} &V_{23}\end{array}\right]$ are elements of Racah matrix. \textit{Wigner 6j-symbol} is a normalized Racah coefficient. When dealing with quantized universal enveloping algebras ${\cal U}_q(\mathfrak{g})$, Racah coefficients and $6j$-symbols are called quantum.

\(6j\)-symbols originated in the works of Wigner~\cite{Wigner1965} and Racah~\cite{Racah1942} on the addition of angular momenta in quantum mechanics. They have lots of applications in physics and mathematics.

As it has been already mentioned, classical $6j$-symbols provide transformations between different angular momentum coupling schemes~\cite{Messiah1999,Wigner1965,Racah1942}. In atomic physics, they serve as building blocks in computation of spectral line intensities and transition probabilities~\cite{Sobelman1972,Racah1942}. Classical $6j$-symbols also allow to compute interaction matrix elements and energy spectra~\cite{Miyagi2023,MartynenkoUlybin2015}. Their generalized version is the transformation matrix between different color bases of scattering amplitudes in QCD~\cite{Arnold2019}. Classical $6j$-symbols also constitute amplitudes in the Ponzano--Regge model~\cite{Roberts1999,PonzanoRegge1968,BarrettNaishGuzman2009}. 

Quantum $6j$-symbols are fusion matrices of conformal blocks in 2d WZW theory~\cite{knizhnikzamolodchikov1984,HouEtAl1990}. In Liouville theory, quantum \(6j\)-symbols of infinite-dimensional representations serve as fusion kernels for integral transformations of conformal blocks~\cite{TeschnerVartanov2014,PonsotTeschner1999,PonsotTeschner2001}. According to Reshetikhin--Turaev approach~\cite{reshetikhinturaev1990,reshetikhinturaev1991}, Wilson loops in 3d Chern--Simons theory coinciding with quantum knot invariants can be computed with the use of $\CR$-matrices eigenvalues and quantum $6j$-symbols~\cite{ItoyamaEtAl2013,MironovMorozov2016,MironovMorozovSleptsov2017,KirillovReshetikhin1989,AlekseevMorozovSleptsov2021}. In topological quantum computation, quantum $6j$-symbols describe fusion and braiding of non-Abelian anyons~\cite{NayakEtAl2008,GilsEtAl2013}. Also, quantum $6j$-symbols constitute amplitudes in the Turaev--Viro model~\cite{TuraevViro1992,Livine2017}. They are also used in the construction of invariants of three-dimensional manifolds~\cite{TuraevViro1992,Livine2017,Pachner1991}.

\paragraph{On connection between associators and $6j$-symbols.} Let us describe how one can come up with formula~\eqref{main}. We deal with the quasitriangular quasi-Hopf quantized universal enveloping (QUE) algebra ${\cal U}(\mathfrak{g})[[\hbar]]$ with the associator $\Phi_\KZ$ and $6j$-symbol $U\Phi_\KZ$. For $q=e^{\pi\mathrm{i}\hbar}>0$ with $\hbar\in\mathrm{i}\mathbb R$, Neshveyev and Tuset~\cite[Theorem~3.1]{NeshveyevTuset2007} established the existence of a unitary Drinfeld twist $\mathcal T$ relating the corresponding quasitriangular discrete $*$-quasi-bialgebras. We write this relation schematically as
\begin{equation}
	{\cal U}(\mathfrak{g})[[\hbar]] \xrightarrow{\cal T} \mathcal{U}_{q}(\mathfrak{g})
\end{equation}
Let us start from the basis in tensor product of three modules $(12)3$ of ${\cal U}(\mathfrak{g})[[\hbar]]$. From the one hand, one can first apply the twist and then the quantum $6j$-symbol to obtain a vector in the basis $1(23)$ of $\mathcal{U}_{q}(\mathfrak{g})$. From the other hand, one can first act by $6j$-symbol of ${\cal U}(\mathfrak{g})[[\hbar]]$ and after that apply a twist. The corresponding diagram
\begin{equation}
    \begin{tikzcd}
	(12)3 \ \ {\cal U}(\mathfrak{g})[[\hbar]] \arrow{rr}{{\cal T}_L} \arrow{dd}{U\Phi_{\rm KZ}} &  & (12)3 \ \ \mathcal{U}_{q}(\mathfrak{g}) \arrow{dd}{{U}_q} \\
	&  &                   \\
	1(23) \ \ {\cal U}(\mathfrak{g})[[\hbar]] \arrow{rr}{{\cal T}_R}                 &  & 1(23) \ \ \mathcal{U}_{q}(\mathfrak{g})                
\end{tikzcd}
\end{equation}
must be commutative, thus,
\begin{equation}
	U_q {\cal T}_L = {\cal T}_R U \Phi_\KZ \quad \Longrightarrow \quad U_q = {\cal T}_R U \Phi_\KZ {\cal T}_L^{-1}
\end{equation}
One can check that indeed such matrices ${\cal T}_R$ and ${\cal T}_L$ exist.

If we rationalize associator, these unitary twists become orthogonal, and we get:
\begin{equation}
	{\cal O}_R^{-1} U_q {\cal O}_L = U \Phi^\KZ_{\mathbb{Q}} 
\end{equation}
One can suppose that these orthogonal matrices rotate the multiplicity block in order equation~\eqref{main} to hold. This indeed takes place as we have checked in~\cite{lanina2026connection}.

\paragraph{Organization of the paper.} In Section~\ref{sec:KZ}, we introduce the KZ equation and define the associator from the solutions of the KZ equation. We describe the Mimachi's results in Section~\ref{sec:Mimachi}. In Section~\ref{sec:GM_to_KZ}, we show how to reduce the Gauss--Manin system to the KZ equation. We compute KZ associator for $\sl_2$ arbitrary representations in Section~\ref{sec:arbitrary-assoc}. In Section~\ref{sec:main}, we prove our main formula~\eqref{main} for arbitrary representations of $\sl_2$ Lie algebra.

\section{The Knizhnik--Zamolodchikov equation}\label{sec:KZ}

Let $V_{r_i}=\operatorname{Sym}^{r_i}\mathbb{C}^{2}$ be an 
irreducible representation of $\mathfrak{sl}_2$
with a highest weight $r_i$ and spin $s_i=r_i/2$.
We consider the tensor product
\begin{equation}
    V_{r_1}\otimes V_{r_2}\otimes V_{r_3}
    \cong \bigoplus_{r_4} V_{r_4}\otimes\mathcal{M}_{r_4},
\end{equation}
where
\begin{equation}
    \mathcal{M}_{r_4}
    =
    \operatorname{Hom}_{\mathfrak{sl}_2}
    \left(V_{r_4},V_{r_1}\otimes V_{r_2}\otimes V_{r_3}\right)
\end{equation}
is the corresponding multiplicity space.

Let $x_i=x_0+i$, $y_i=y_0+i$, and $w_i=w_0+i$ denote the intermediate spins in the
$(12)$, $(23)$, and $(13)$ coupling channels, respectively.
Their minimal admissible
values are given by
\begin{align}
    x_0 &= \max\left\{|s_1-s_2|,|s_3-s_4|\right\},\\
    y_0 &= \max\left\{|s_2-s_3|,|s_1-s_4|\right\},\\
    w_0 &= \max\left\{|s_1-s_3|,|s_2-s_4|\right\},
\end{align}
and their maximal admissible values are
\begin{align}
    x_+ &= \min\left\{s_1+s_2,s_3+s_4\right\},\\
    y_+ &= \min\left\{s_2+s_3,s_1+s_4\right\},\\
    w_+ &= \min\left\{s_1+s_3,s_2+s_4\right\}.
\end{align}
For a nonzero admissible multiplicity space (including the usual spin parity condition), the three coupling bases have the same dimension. Thus,
\begin{equation}
    m:=x_+-x_0=y_+-y_0=w_+-w_0,
    \qquad
    \dim\mathcal{M}_{r_4}=m+1.
\end{equation}
The Knizhnik--Zamolodchikov (KZ) equation on the multiplicity
space $\mathcal{M}_{r_4}$ takes the form
\begin{equation}
    \frac{dG(z)}{dz}
    =
    \hbar\left(
        \frac{A}{z}+\frac{B}{z-1}
    \right)G(z),
    \label{eq:KZ}
\end{equation}
where $A$ and $B$ are the split Casimir
operators $\Omega_{12}=\Omega\otimes \mathds{1}$ and $\Omega_{23} = \mathds{1} \otimes \Omega$, respectively, with
\begin{equation}
    \Omega
    =
    E\otimes F+F\otimes E+\frac{1}{2}H\otimes H.
\end{equation}
In the basis associated with the $(12)$ coupling channel,
the matrix $A$ is diagonal:
\begin{equation}
    A=\operatorname{diag}(\alpha_0,\ldots,\alpha_m),
    \qquad
    \alpha_i=x_i(x_i+1)-s_1(s_1+1)-s_2(s_2+1).
    \label{eq:A}
\end{equation}
Similarly, in the basis associated with the $(23)$ coupling
channel, the split Casimir $\Omega_{23}$ is represented by
the diagonal matrix
\begin{equation}
    B_d=\operatorname{diag}(\beta_0,\ldots,\beta_m),
    \qquad
    \beta_j=y_j(y_j+1)-s_2(s_2+1)-s_3(s_3+1).
    \label{eq:B_diag}
\end{equation}
The transformation between these two bases
is given by the classical Racah matrix $U$, whose entries are
expressed in terms of the Wigner $6j$-symbols. So we have
\begin{equation}
    B=U^{-1}B_dU=U^{T}B_dU.
    \label{eq:B}
\end{equation}
Note that, although the Racah matrix is orthogonal,
it is not necessarily symmetric for arbitrary representations.\\
Let $G_0(z)$ and $G_1(z)$ be the canonical fundamental solutions
of \eqref{eq:KZ}, normalized by
\begin{align}
    G_0(z)&=g_0(z)z^{\hbar A},
    & g_0(0)&=\mathds{1}\,, \\
    G_1(z)&=g_1(z)(1-z)^{\hbar B},
    & g_1(1)&=\mathds{1}\,,
\end{align}
where $g_0$ and $g_1$ are analytic in neighborhoods of
$z=0$ and $z=1$, respectively.
For generic, sufficiently small $\hbar$, the Drinfeld
associator is defined as the connection matrix
\begin{equation}
        \Phi_{\mathrm{KZ}}=G_1^{-1}(z)G_0(z).
    \label{eq:associator}
\end{equation}
Our objective is to obtain an explicit expression for
$\Phi_{\mathrm{KZ}}$ for arbitrary admissible values of
$r_1,r_2,r_3$, and $r_4$.

\section{Mimachi connection formula}\label{sec:Mimachi}

In this section, we recall Mimachi’s results on the connection problem for Selberg-type integrals~\cite{mimachi2013connection} and establish the relations needed for their subsequent application to the KZ equation. In Subsection~\ref{sec:GM}, we introduce the Gauss–Manin system associated with these integrals, describe two bases of scalar solutions around \(z=0\) and \(z=1\), and present Mimachi’s explicit formula for the corresponding connection coefficients. In Subsection~\ref{sec:sol-GM}, we establish the correspondence between scalar and vector-valued solutions of the Gauss–Manin system and derive an explicit expression for the scalar integral in terms of the components of the vector-valued solution.

\subsection{The Gauss--Manin system for Selberg-type integrals}\label{sec:GM}

To obtain an explicit expression for the Drinfeld associator,
we make use of the connection formulas for Selberg-type integrals
derived by Mimachi~\cite{mimachi2013connection}.
Consider the multivalued function
\begin{equation}
    u(t,z)=
    \prod_{1\leq \mu<\nu\leq m}(t_\nu-t_\mu)^g
    \prod_{\nu=1}^{m}
    t_\nu^a(1-t_\nu)^b(t_\nu-z)^c,
    \label{eq:Selberg_weight}
\end{equation}
where $a,b,c,g$ are complex parameters to be specified below. Note that throughout the paper, an empty product is understood to be equal to $1$.
A loaded cycle is a geometric integration cycle equipped with a branch of the multivalued function \(u(t,z)\)  (a choice of branch). We denote the
resulting section by $u_\Delta$. The loading is continued along with
the cycle when $z$ varies and it is not a global replacement of $u$ by
its absolute value. For a suitable loaded cycle $\gamma$, define the Selberg-type
integral
\begin{equation}
    I_\gamma(z)=
    \int_\gamma u(t,z)\,dt_1\cdots dt_m.
    \label{eq:Selberg_period}
\end{equation}
Following Mimachi, we introduce the rational functions
\begin{equation}
    \widetilde{\varphi}_i(t)=
    \sum_{\sigma\in S_m}
    \prod_{\nu=1}^{i}\frac{1}{t_{\sigma(\nu)}}
    \prod_{\nu=i+1}^{m}\frac{1}{t_{\sigma(\nu)}-1},
    \qquad i=0,\ldots,m,
\end{equation}
where $S_m$ is the permutation group. Define the corresponding integrals
\begin{equation}
    F_i^\gamma(z)=
    \int_\gamma u(t,z)\widetilde{\varphi}_i(t)\,
    dt_1\cdots dt_m.
\end{equation}
The vector
\begin{equation}
    \mathcal{F}^{\gamma}(z)=
    \begin{pmatrix}
        F_0^\gamma(z)\\
        \vdots\\
        F_m^\gamma(z)
    \end{pmatrix}
\end{equation}
satisfies the Gauss--Manin system: which governs
these periods as $z$ varies and the loaded cycle is transported.
Differentiating the integrals with respect to $z$ and reducing the
resulting integrands by integration by parts gives
\begin{equation}
    \frac{d\mathcal{F}^{\gamma}(z)}{dz}
    =
    \left(
        \frac{M_1}{z}+\frac{M_2}{z-1}
    \right)\mathcal{F}^{\gamma}(z),
    \label{eq:Gauss_Manin}
\end{equation}
where $M_1$ and $M_2$ are lower and upper bidiagonal matrices,
respectively. 
\begin{align}
    (M_1)_{ii}
    &=i\left(a+c+\frac{(i-1)g}{2}\right),\label{eq:M1_ii}\\
    (M_1)_{i,i-1}
    &=i\left(b+\frac{(m-i)g}{2}\right),\\
    (M_2)_{ii}
    &=(m-i)\left(b+c+\frac{(m-i-1)g}{2}\right),\\
    (M_2)_{i,i+1}
    &=(m-i)\left(a+\frac{ig}{2}\right),
    \label{eq:M2_ii+1}
\end{align}
The scalar integral \eqref{eq:Selberg_period} satisfies
a linear differential equation of order $m+1$ with regular
singular points at $z=0,1,\infty$.
The connection problem between its local solutions at
$z=0$ and $z=1$ was solved explicitly by Mimachi in terms
of $q$-Racah polynomials.\\
Our strategy is to establish an equivalence between
the Gauss--Manin system \eqref{eq:Gauss_Manin} and the KZ
equation \eqref{eq:KZ}, and subsequently to use Mimachi's
connection formulas to compute the Drinfeld associator.\\
Following Mimachi~\cite{mimachi2013connection}, we introduce two
fundamental sets of solutions of the scalar differential equation
associated with \eqref{eq:Gauss_Manin}, in neighborhoods of
$z=0$ and $z=1$, respectively.\\
For $0<z<1$, consider the integration domains
\begin{align}
    \Delta_i^{(0)}(z)
    &=
    \left\{
    0<t_1<\cdots<t_i<z,\quad
    1<t_{i+1}<\cdots<t_m
    \right\},\\
    \Delta_k^{(1)}(z)
    &=
    \left\{
    t_1<\cdots<t_{m-k}<0,\quad
    z<t_{m-k+1}<\cdots<t_m<1
    \right\}.
\end{align}
The corresponding Selberg-type integrals are defined by
\begin{align}
    I_i(z)
    &=m!\int_{\Delta_i^{(0)}(z)}
    u_{\Delta_i^{(0)}}(t,z)\,d^mt,\\
    J_k(z)
    &=m!\int_{\Delta_k^{(1)}(z)}
    u_{\Delta_k^{(1)}}(t,z)\,d^mt\,.
\end{align}
For generic values of the parameters, the sets
$\{I_i(z)\}_{i=0}^{m}$ and $\{J_k(z)\}_{k=0}^{m}$
form fundamental sets of local solutions around $z=0$
and $z=1$, respectively. Their asymptotic behavior is
given by
\begin{align}
    I_i(z)
    &=
    L_i z^{\lambda_i}\bigl(1+\mathcal{O}(z)\bigr),
    \qquad z\to 0,\\
    J_k(z)
    &=
    M_k(1-z)^{\rho_k}
    \bigl(1+\mathcal{O}(1-z)\bigr),
    \qquad z\to 1,
    \label{eq:local_asymptotics}
\end{align}
where
\begin{align}
    \lambda_i
    &=(a+c+1)i+\frac{i(i-1)}{2}g, \label{eq:characteristic_exponents1}\\
    \rho_k
    &=(b+c+1)k+\frac{k(k-1)}{2}g.
    \label{eq:characteristic_exponents2}
\end{align}
The normalization coefficients $L_i$ and $M_k$ are
expressed in terms of the Selberg integral:
\begin{align}
    L_i
    &=m!\,
    \mathcal{S}_i\left(a+1,c+1;\frac{g}{2}\right)
    \mathcal{S}_{m-i}\left(-a-b-c-(m-1)g-1,b+1;\frac{g}{2}\right), \label{eq:Selberg_normalizations1}\\
    M_k
    &=m!\,
    \mathcal{S}_k\left(b+1,c+1;\frac{g}{2}\right)
    \mathcal{S}_{m-k}\left(-a-b-c-(m-1)g-1,a+1;\frac{g}{2}\right),
    \label{eq:Selberg_normalizations2}
\end{align}
where
\begin{equation}
    \mathcal{S}_n(\alpha,\beta;\eta)
    =
    \frac{1}{n!}
    \prod_{\ell=0}^{n-1}
    \frac{
        \Gamma(\alpha+\ell\eta)
        \Gamma(\beta+\ell\eta)
        \Gamma(1+(\ell+1)\eta)
    }{
        \Gamma(\alpha+\beta+(n+\ell-1)\eta)
        \Gamma(1+\eta)
    },
    \qquad \mathcal{S}_0=1.
    \label{eq:Selberg_formula}
\end{equation}
Since both sets form bases of the same solution space,
they are related by a constant connection matrix
$P=(p_{ik})_{i,k=0}^{m}$:
\begin{equation}
    I_i(z)=\sum_{k=0}^{m}p_{ik}J_k(z)\,,
    \label{eq:Mimachi_connection}
\end{equation}
where
\begin{equation}
\begin{aligned}
p_{ik}(a,b,c;g)
&=
\frac{1-\mathrm{e}(2(b+c))q^{2k-1}}
     {1-\mathrm{e}(2(b+c))q^{k-1}}
\frac{(\mathrm{e}(2(a+b+c))q^{m-1},q^{-m};q)_i}
     {(\mathrm{e}(2a),q;q)_i}
\\
&\quad{}\times
\frac{(\mathrm{e}(2(b+c)),\mathrm{e}(2c);q)_k}
     {(\mathrm{e}(2(b+c))q^m,\mathrm{e}(-2a)q^{1-m};q)_k}
\frac{(\mathrm{e}(2a);q)_m}
     {(\mathrm{e}(2(b+c));q)_m}
\\
&\quad{}\times
\mathrm{e}\bigl((-m-k)a+(m-i)b+(m-i-k)c\bigr)\,q^i
\\
&\quad{}\times
{}_4\phi_3\!\left(
\begin{matrix}
q^{-i}, & \mathrm{e}(2(a+c))q^{i-1},
        & q^{-k}, & \mathrm{e}(2(b+c))q^{k-1}\\
\mathrm{e}(2c), & q^{-m}, & \mathrm{e}(2(a+b+c))q^{m-1}
\end{matrix}
\,;\,q,q
\right).
\end{aligned}
\label{eq:mimachi-connection-coefficient}
\end{equation}
Here $\mathrm{e}(A)=\exp(\mathrm{i}\pi A)$ and $q=\exp(\mathrm{i}\pi g)$.
We use $(a_1,\ldots,a_r;q)_n=\prod_{j=1}^r\prod_{\ell=0}^{n-1}(1-a_jq^\ell)$.

\subsection{Fundamental solutions of the Gauss--Manin system}\label{sec:sol-GM}

Let us now fix a loaded cycle $\gamma$ and establish the
relation between the vector-valued solution $\mathcal{F}(z)$
of the Gauss--Manin system and the corresponding scalar
solution $I(z)$. The same construction applies to the
solutions $J(z)$.\\
For generic parameters the forms $\widetilde{\varphi}_i\,d\mathbf t$
form a basis of the twisted de Rham cohomology. We need only the following
notion of equivalence: two forms are identified if their integrals,
weighted by $u$, agree over every admissible loaded cycle. In this sense,
\begin{equation}
    [d\mathbf{t}]
    =\sum_{i=0}^{m}l_i(z)[\widetilde{\varphi}_i\,d\mathbf{t}],
    \qquad I(z)=\sum_{i=0}^{m}l_i(z)F_i(z),
    \label{eq:scalar_decomposition}
\end{equation}
where $d\mathbf t=dt_1\wedge\cdots\wedge dt_m$.
Repeated differentiation yields
\begin{equation}
    \begin{pmatrix} I(z)\\ I'(z)\\ \vdots\\ I^{(m)}(z)\end{pmatrix}
    =C(z)\begin{pmatrix} F_0(z)\\ F_1(z)\\\vdots\\ F_m(z)\end{pmatrix},
    \label{eq:scalar_vector_relation}
\end{equation}
where $C(z)$ is an $(m+1)\times(m+1)$ matrix.\\
For our purposes, however, it is sufficient to determine
the first row of $C(z)$, namely the coefficients $l_i(z)$
in the decomposition \eqref{eq:scalar_decomposition}.
Their explicit expressions will be derived below.

\begin{theorem}
\label{thm:scalar_period_decomposition}
Let $\mathcal{F}^{\gamma}(z)$ be the solution of the
Gauss--Manin system \eqref{eq:Gauss_Manin} associated
with a loaded cycle $\gamma$, and let
\begin{equation}
    I_\gamma(z)=\langle 1\rangle_\gamma
    =\int_\gamma u(t,z)\,d\mathbf{t}
\end{equation}
be the corresponding scalar Selberg-type integral.
The scalar integral
can be expressed in terms of the components of
$\mathcal{F}^{\gamma}(z)$ as
\begin{equation}
        \langle 1\rangle_\gamma
        =
        \sum_{i=0}^{m}l_i(z)F_i^\gamma(z)\,,
    \label{eq:scalar_period_expansion}
\end{equation}
where the coefficients $l_i(z)$ are given explicitly by
\begin{equation}
    l_i(z)=\frac{z^i(z-1)^{m-i}}{i!(m-i)!}
    \frac{
        \displaystyle\prod_{p=0}^{i-1}
        \left(a+\frac{pg}{2}\right)
        \displaystyle\prod_{q=0}^{m-i-1}
        \left(b+\frac{qg}{2}\right)
    }{   \displaystyle\prod_{n=0}^{m-1}
        \left(
            1+a+b+c+\frac{(m+n-1)g}{2}
        \right) }\,.
\label{eq:general_li}
\end{equation}

\end{theorem}

\paragraph{Proof}

Introduce the notation
\begin{equation}
    \mathcal A_\nu=\frac{1}{t_\nu},
    \qquad
    \mathcal B_\nu=\frac{1}{t_\nu-1}.
\end{equation}
Consider the generating function
\begin{equation}
    \mathcal W(P,Q)=
    \prod_{\nu=1}^{m}
    \left(1+P\mathcal A_\nu+Q\mathcal B_\nu\right)=
    \sum_{\substack{p,q\geq 0\\p+q\leq m}}
    P^pQ^q E_{p,q}(t).
    \label{eq:generating_Epq}
\end{equation}
Define the corresponding periods
\begin{equation}
    T_{p,q}(z)=
    \int_\gamma u(t,z)E_{p,q}(t)\,d^mt.
\end{equation}
Note that
\begin{equation}
    T_{0,0}=I_\gamma \qquad 
        F_i^\gamma=i!(m-i)!T_{i,m-i}.
    \label{eq:F_boundary_T}
\end{equation}
Thus, it is sufficient to express $T_{0,0}$
in terms of the boundary periods $T_{p,q}$
satisfying $p+q=m$.

Let
\begin{equation}
    \omega_\nu=1+P\mathcal A_\nu+Q\mathcal B_\nu
\end{equation}
and introduce the auxiliary functions
\begin{equation}
    V_\nu(t)=
    (t_\nu-z)\prod_{\mu\neq\nu}\omega_\mu.
\end{equation}
By Stokes' theorem,
\begin{equation}
    0=
    \int_\gamma
    \sum_{\nu=1}^{m}
    \frac{\partial}{\partial t_\nu}
    \left(u(t,z)V_\nu(t)\right)d^mt.
    \label{eq:twisted_stokes}
\end{equation}
we obtain
\begin{align}
    0=\int_\gamma u(t,z)
    \Bigg[
    &\sum_{\nu=1}^{m}
    \left(
        1+a+b+c
        -az\mathcal A_\nu
        +b(1-z)\mathcal B_\nu
    \right)
    \prod_{\mu\neq\nu}\omega_\mu
    +
    g\sum_{\nu=1}^{m}
    \sum_{\mu\neq\nu}
    \frac{t_\nu-z}{t_\nu-t_\mu}
    \prod_{\lambda\neq\nu}\omega_\lambda
    \Bigg]d^mt.
    \label{eq:stokes_expanded}
\end{align}
or, in a more convenient form
\begin{align}
    0=\int_\gamma u(t,z)\Bigg[
    &\sum_{\nu=1}^{m}
    \left(
        1+a+b+c-az\mathcal A_\nu+b(1-z)\mathcal B_\nu
    \right)
    \prod_{\mu\neq\nu}w_\mu+
    \nonumber\\
    &+g\sum_{\nu<\mu}
    \Big(
        1+P(\mathcal A_\nu+\mathcal A_\mu)
        +Q(\mathcal B_\nu+\mathcal B_\mu)
        -zP\mathcal A_\nu \mathcal A_\mu
        +(1-z)Q\mathcal B_\nu \mathcal B_\mu
    \Big)
    \prod_{\lambda\neq\nu,\mu}w_\lambda
    \Bigg]d^mt.
    \label{eq:stokes_symmetrized}
\end{align}
Let us fix \(n=p+q\). Now we compare the coefficients of \(P^{p}Q^{q}\) and obtain the recurrence relation we need:
\begin{equation}
\begin{aligned}
    0={}&
    (m-p-q)
    \left(
        1+a+b+c+\frac{g}{2}(m+p+q-1)
    \right)T_{p,q}
    -z(p+1)
    \left(a+\frac{gp}{2}\right)T_{p+1,q}
    +(1-z)(q+1)
    \left(b+\frac{gq}{2}\right)T_{p,q+1}.
\end{aligned}
\label{eq:general_Tpq_recurrence}
\end{equation}
Introduce the notation
\begin{equation}
    \Delta_n=
    1+a+b+c+\frac{g}{2}(m+n-1).
\end{equation}
For $p+q<m$, the recurrence relation
\eqref{eq:general_Tpq_recurrence} can be
rewritten as
\begin{equation}
\begin{aligned}
    T_{p,q}
    ={}&
    \frac{
        z(p+1)\left(a+\frac{gp}{2}\right)
    }{
        (m-p-q)\Delta_{p+q}
    }T_{p+1,q}
    +
    \frac{
        (z-1)(q+1)\left(b+\frac{gq}{2}\right)
    }{
        (m-p-q)\Delta_{p+q}
    }T_{p,q+1}.
\end{aligned}
\label{eq:general_lattice_recurrence}
\end{equation}
This recurrence admits a natural interpretation
as a sum over paths on an integer lattice.

Each lattice point $(p,q)$ corresponds to
the period $T_{p,q}$. Starting from this point,
one can perform either a horizontal step
\begin{equation}
    (p,q)\longrightarrow(p+1,q)
\end{equation}
with weight
\begin{equation}
    {\cal W}_A(p,q)=
    \frac{
        z(p+1)\left(a+\frac{gp}{2}\right)
    }{
        (m-p-q)\Delta_{p+q}
    },
\end{equation}
or a vertical step
\begin{equation}
    (p,q)\longrightarrow(p,q+1)
\end{equation}
with weight
\begin{equation}
    {\cal W}_B(p,q)=
    \frac{
        (z-1)(q+1)\left(b+\frac{gq}{2}\right)
    }{
        (m-p-q)\Delta_{p+q}
    }.
\end{equation}
Starting from $(0,0)$ and applying the recurrence
successively, we reach the boundary $p+q=m$
after exactly $m$ steps.\\
Consider an arbitrary path connecting $(0,0)$
to the boundary point $(i,m-i)$.
Such a path contains exactly $i$ horizontal
steps and $m-i$ vertical steps. Summing over all boundary points, we obtain
\begin{equation}
    T_{0,0}
    =
    \sum_{i=0}^{m}
    \frac{
        z^i(z-1)^{m-i}
        \displaystyle\prod_{p=0}^{i-1}
        \left(a+\frac{gp}{2}\right)
        \displaystyle\prod_{q=0}^{m-i-1}
        \left(b+\frac{gq}{2}\right)
    }{
        \displaystyle\prod_{n=0}^{m-1}
        \left(
            1+a+b+c+\frac{g}{2}(m+n-1)
        \right)
    }
    T_{i,m-i}.
\label{eq:T00_general_solution}
\end{equation}
Finally, we obtain
\begin{equation}
    I_\gamma(z)=
    \sum_{i=0}^{m}
    \frac{
        z^i(z-1)^{m-i}
        \displaystyle\prod_{p=0}^{i-1}
        \left(a+\frac{pg}{2}\right)
        \displaystyle\prod_{q=0}^{m-i-1}
        \left(b+\frac{gq}{2}\right)
    }{
        i!(m-i)!
        \displaystyle\prod_{n=0}^{m-1}
        \left(
            1+a+b+c+\frac{g}{2}(m+n-1)
        \right)
    }
    F_i^\gamma(z).
\label{eq:final_general_decomposition}
\end{equation}

\section{Reduction of the Gauss--Manin system to the KZ equation}\label{sec:GM_to_KZ}

In this section, we establish an explicit relation between
the Gauss--Manin system \eqref{eq:Gauss_Manin} and the
Knizhnik--Zamolodchikov equation \eqref{eq:KZ}.
Our aim is to construct an invertible matrix $T(z)$ such that
\begin{equation}
    \mathcal{F}(z)=T(z)G(z).
    \label{eq:gauge_transformation}
\end{equation}
\begin{theorem}\label{thm:GM_KZ}
    Let $V_{r_1},V_{r_2},V_{r_3},V_{r_4}$ be
    finite-dimensional irreducible representations of
    $\mathfrak{sl}_2$ such that the multiplicity space
    \begin{equation}
        \mathcal{M}_{r_4}
        =
        \operatorname{Hom}_{\mathfrak{sl}_2}
        (V_{r_4},V_{r_1}\otimes V_{r_2}\otimes V_{r_3})
    \end{equation}
    has dimension $m+1$.
    
    For the parameters
    \begin{equation}
    \begin{aligned}
        a&=\hbar(x_0+y_0-w_0+1)-1,\\
        b&=-\hbar(x_0+y_0+w_0+2m+1),\\
        c&=\hbar(x_0-y_0+w_0+1),\\
        g&=2\hbar,
    \end{aligned}
    \label{eq:representation_parameters}
    \end{equation}
    the Gauss--Manin system associated with the
    Selberg-type integral is equivalent to the
    Knizhnik--Zamolodchikov equation on
    $\mathcal{M}_{r_4}$.
    
    For sufficiently small nonzero generic $\hbar$,
    the gauge transformation is explicitly given by
    \begin{equation}
        T(z)=s(z)D\cdot H(z)\cdot Q\cdot E,
    \end{equation}
    where the individual factors are defined by
    \eqref{eq:diagonal_gauge},
    \eqref{eq:binomial_gauge},
    \eqref{eq:Q_matrix},
    \eqref{eq:E_matrix}, and
    \eqref{eq:scalar_gauge}.
\end{theorem}
\paragraph{Proof}
Throughout the proof all matrix and vector indices run from $0$ to
$m$, unless stated otherwise. For a column vector $V$, we write
$[V]_i$ for its $i$-th component, reserving $(a)_n$ for the Pochhammer symbol.
First, we define the parameters $a,b,c,g$ in the Selberg-type integral in terms of the parameters of the KZ equation, using the correspondence of the characteristic exponents of the solutions.
\begin{equation}
    a=\hbar X-1,\qquad
    b=\hbar Y,\qquad
    c=\hbar Z,\qquad
    g=2\hbar\,,
    \label{eq:XYZ_definition}
\end{equation}
\begin{equation}
    \begin{aligned}
        X&=x_0+y_0-w_0+1,\\
        Y&=-x_0-y_0-w_0-2m-1,\\
        Z&=x_0-y_0+w_0+1.
    \end{aligned}
    \label{eq:XYZ}
\end{equation}
\begin{enumerate}

    \item \textbf{Transformation D}\\

Substituting the parameters \eqref{eq:XYZ_definition}
into \eqref{eq:M1_ii}--\eqref{eq:M2_ii+1}, we obtain
\begin{align}
    (M_1)_{ii}
    &=i\left[\hbar(X+Z+i-1)-1\right],\\
    (M_1)_{i,i-1}
    &= \hbar \, i (Y+m-i),\\
    (M_2)_{ii}
    &=\hbar(m-i)(Y+Z+m-i-1),\\
    (M_2)_{i,i+1}
    &=(m-i)\left[\hbar(X+i)-1\right].
    \label{eq:GM_residues_specialized}
\end{align}

Unlike the KZ equation, the Gauss--Manin system contains
terms that are not proportional to $\hbar$.
We first introduce a diagonal transformation that simplifies
the off-diagonal entries of both residue matrices.

Let
\begin{equation}
    D=\operatorname{diag}(\delta_0,\ldots,\delta_m),
\end{equation}
and define
\begin{equation}
    \mathcal{F}(z)=D{\mathcal{F}_1}(z).
\end{equation}
Since $D$ is independent of $z$, the transformed system reads
\begin{equation}
    \frac{d{\mathcal{F}_1}}{dz}
    =
    \left(\frac{K}{z}+\frac{\mathsf{J}}{z-1}\right)
    {\mathcal{F}_1},
    \qquad
    K=D^{-1}M_1D,\quad \mathsf{J}=D^{-1}M_2D.
\end{equation}
The diagonal entries of the residue matrices remain
unchanged, while their off-diagonal entries transform as
\begin{align}
    K_{i,i-1}
    &=
    \hbar \, i(Y+m-i)\frac{\delta_{i-1}}{\delta_i},\\
    \mathsf{J}_{i,i+1}
    &=
    (m-i)\left[\hbar(X+i)-1\right]
    \frac{\delta_{i+1}}{\delta_i}.
\end{align}
We choose the ratio of consecutive diagonal entries
according to
\begin{equation}
    \frac{\delta_i}{\delta_{i-1}}
    =
    \frac{\hbar(Y+m-i)}
    {1-\hbar(X+i-1)},\qquad 
    \delta_0=1.
\end{equation}
Iterating this relation yields
\begin{equation}
    \delta_i=
    \frac{\hbar^i(Y+m-i)_i}
    {\displaystyle\prod_{p=0}^{i-1}
    \left[1-\hbar(X+p)\right]}
    ,
    \label{eq:diagonal_gauge}
\end{equation}
where $(a)_n$ denotes the Pochhammer symbol,
\begin{equation}
    (a)_n=\prod_{p=0}^{n-1}(a+p),
    \qquad (a)_0=1.
\end{equation}

With this choice, the transformed residues take the form
\begin{align}
    K_{ii}
    &=i\left[\hbar(X+Z+i-1)-1\right],\\
    K_{i,i-1}
    &=i\left[1-\hbar(X+i-1)\right],\\
    \mathsf{J}_{ii}
    &=\hbar(m-i)(Y+Z+m-i-1),\\
    \mathsf{J}_{i,i+1}
    &=-\hbar(m-i)(Y+m-i-1).
    \label{eq:KJ_entries}
\end{align}

\item \textbf{Transformation H(z)}\\

We now seek to make all entries of the matrix \(K\) to be proportional to \(\hbar\) as well.
\begin{equation}
    K=K^{(0)}+\hbar K^{(1)},
\end{equation}
where
\begin{equation}
    K^{(0)}_{ii}=-i,\qquad
    K^{(0)}_{i,i-1}=i.
    \label{eq:K0}
\end{equation}
Consider the $\hbar$-independent part of the
transformed differential system:
\begin{equation}
    \frac{d{\mathcal{F}}_1}{dz}
    =
    \frac{K^{(0)}}{z}{\mathcal{F}_1}.
\end{equation}
Its fundamental matrix can be written as $z^{K^{(0)}}$.
We seek a gauge transformation that removes precisely
this part of the connection.

Thus, the desired matrix is
\begin{equation}
    H_{ip}(z)=
    \begin{cases}
        (-1)^p\displaystyle\binom{i}{p}z^{-p},
        & p\leq i,\\
        0,&p>i.
    \end{cases}
    \label{eq:binomial_gauge}
\end{equation}
We now perform the transformation
\begin{equation}
    \mathcal{F}_1(z)=H(z)\mathcal{F}_2(z),
\end{equation}
Although $H(z)$ depends on $z$, the transformed system
can again be written in Fuchsian form with constant
residues:
\begin{equation}
    \frac{d\mathcal{F}_2}{dz}
    =
    \hbar\left(
        \frac{\mathsf{L}}{z}+\frac{N}{z-1}
    \right)\mathcal{F}_2
    .
    \label{eq:LN_system}
\end{equation}
Here $\mathsf{L}$ is an upper bidiagonal matrix with entries
\begin{align}
    \mathsf{L}_{pp}
    &=p(X+Z+p-1)=:\lambda_p,\\
    \mathsf{L}_{p,p+1}
    &=-(m-p)(Y+m-p-1),
    \label{eq:L_entries}
\end{align}
whereas $N$ is tridiagonal:
\begin{align}
    N_{pp}
    &=pY+(m-p)Z+2p(m-p), \label{eq:N_entries1}\\
    N_{p,p+1}
    &=-\mathsf{L}_{p,p+1}, \label{eq:N_entries2}\\
    N_{p,p-1}
    &=p(Z+p-1).
    \label{eq:N_entries3}
\end{align}
All other matrix elements vanish.

\item \textbf{Transformation Q}\\
We now seek a constant change of basis that identifies
the residue matrix $\mathsf{L}$ with the corresponding
split Casimir operator, up to scalar shifts.

One can verify that the matrices \(\mathsf{L}\) and \(A-\alpha_0 \cdot\mathds{1}\) have the same eigenvalues:
\begin{equation}
    \lambda_p=p(X+Z+p-1)=\alpha_p-\alpha_0
\end{equation}
Therefore, we diagonalize \(\mathsf{L}\) with matrix $Q$:
\begin{equation}
    Q_{pj}=
    \begin{cases}
        \displaystyle
        \prod_{t=p}^{j-1}
        \frac{\mathsf{L}_{t,t+1}}{\lambda_j-\lambda_t},
        &p<j,\\[8pt]
        1,&p=j,\\
        0,&p>j.
    \end{cases}
    \label{eq:Q_matrix}
\end{equation}
Consequently,
\begin{equation}
 Q^{-1}\mathsf{L}Q=\operatorname{diag}(\lambda_0,\ldots,\lambda_m)
 =A-\alpha_0 \mathds{1}.
\label{eq:Q_diagonalization}
\end{equation}
We now perform the constant change of basis
\begin{equation}
    \mathcal{F}_2(z)=Q\mathcal{F}_3(z).
\end{equation}
Equation \eqref{eq:LN_system} becomes
\begin{equation}
    \frac{d\mathcal{F}_3}{dz}
    =
    \hbar\left(
        \frac{A-\alpha_0\mathds{1}}{z}
        +\frac{W}{z-1}
    \right)\mathcal{F}_3\,.
    \label{eq:W_system}
\end{equation}

At this stage, the first residue already coincides with
the first KZ residue up to an additive scalar matrix.
It remains to identify the second residue $W=Q^{-1}NQ$.
It is tridiagonal, with the following entries (off-diagonal formulas
are for $j=1,\ldots,m$ and diagonal formulas for $j=0,\ldots,m$).

\begin{equation}
    \begin{aligned}
        W_{j,j-1}&=N_{j,j-1},\\
        W_{jj}&=N_{jj}+\mathbb{I}(j>0)\cdot N_{j,j-1}Q_{j-1,j}-\mathbb{I}(j<m)\cdot N_{j+1,j}Q_{j,j+1},\\
        W_{j-1,j}
        &=
        \frac{
            (X+j-1)(-Y+j-m)(j-m-1)
        }{
            (X+Z+2j-3)(X+Z+2j-2)^2
            (X+Z+2j-1)
        }\times\\
        &\quad\times
        (X+Z+j-2)(X+Z+j+m-1)
        (X+Y+Z+j+m-2),
    \end{aligned}
    \label{eq:W_entries}
\end{equation}
where $\mathbb{I}$ denotes the indicator function.

\item \textbf{Transformation E}\\
The tridiagonal Casimir matrix $B$ has nonzero adjacent entries for
an admissible block. The entries above obey
$W_{jj}=B_{jj}-\beta_m$ and
$W_{j-1,j}W_{j,j-1}=B_{j,j-1}^2$ (see Appendix~\ref{sec:A}).
We therefore seek a diagonal transformation satisfying
\begin{equation}
    E^{-1}WE=B-\beta_m\mathds{1}.
    \label{eq:E_similarity}
\end{equation}
Let
\begin{equation}
    E=\operatorname{diag}(\varepsilon_0,\ldots,\varepsilon_m),
    \qquad \varepsilon_0=1\,,
\end{equation}
\begin{equation}
    \varepsilon_j
    =
    \prod_{t=1}^{j}
    \frac{t(Z+t-1)}{B_{t,t-1}}\,.
    \label{eq:E_matrix}
\end{equation}
Performing the change of basis
\begin{equation}
    \mathcal{F}_3(z)=E\mathcal{F}_4(z),
\end{equation}
we arrive at the differential system
\begin{equation}
    \frac{d\mathcal{F}_4}{dz}
    =
    \hbar\left(
        \frac{A-\alpha_0\mathds{1}}{z}
        +
        \frac{B-\beta_m\mathds{1}}{z-1}
    \right)\mathcal{F}_4\,.
    \label{eq:shifted_KZ}
\end{equation}
Thus, the transformed Gauss--Manin system coincides
with the KZ equation up to scalar shifts of the two
residue matrices.

\item \textbf{Scalar shifts}\\

The remaining scalar shifts in \eqref{eq:shifted_KZ}
can be removed by introducing the function
\begin{equation}
    s(z)=z^{-\hbar\alpha_0}(1-z)^{-\hbar\beta_m}.
    \label{eq:scalar_gauge}
\end{equation}
Indeed, substituting
\begin{equation}
    \mathcal{F}_4(z)=s(z)G(z)
\end{equation}
into \eqref{eq:shifted_KZ} gives
\begin{equation}
        \frac{dG}{dz}
        =
        \hbar\left(
            \frac{A}{z}+\frac{B}{z-1}
        \right)G
    .
\end{equation}
This is precisely the original Knizhnik--Zamolodchikov equation. Combining all transformations gives us
\begin{equation}
        \mathcal{F}(z)
        =
        s(z)D\cdot H(z)\cdot Q\cdot E\cdot G(z)\,.
    \label{eq:full_gauge_transformation}
\end{equation}

\end{enumerate}

\section{Drinfeld Associator for arbitrary representations}\label{sec:arbitrary-assoc}

In this section, we use the reduction established in Section~\ref{sec:GM_to_KZ} to compute the Drinfeld associator for arbitrary finite-dimensional representations of \(\mathfrak{sl}_2\). In Subsection~\ref{subsec:scalar_reconstruction}, we show how to reconstruct a vector-valued solution of the KZ equation from a single Selberg-type integral by means of differential operators. In Subsections~\ref{sec:sol-0} and~\ref{sec:sol-1}, we use the asymptotic behavior of the corresponding integrals to construct the canonical fundamental solutions normalized at \(z=0\) and \(z=1\), respectively. Finally, in Subsection~\ref{sec:assoc}, we apply Mimachi’s connection formula to derive an explicit expression for the matrix elements of \(U\Phi_{\mathrm{KZ}}\) in terms of the scalar connection coefficients and the normalization factors.

\subsection{Solution of KZ equation }\label{subsec:scalar_reconstruction}
In this subsection $G(z)$ denotes a single column solution of the
KZ equation, rather than a fundamental matrix, and $v(z)$ is also a
column vector. We fix an arbitrary admissible loaded cycle $\gamma$
and transport it locally with $z$. Its periods $I(z)$ and
$\mathcal F(z)$ determine one solution through
\eqref{eq:full_gauge_transformation}. Since the construction is
independent of the choice of cycle, it applies to each of the basis
periods $I_i$ and $J_k$ later on. We suppress the cycle label here.
We now show that the entire vector-valued solution of the
KZ equation can be reconstructed from a single scalar
solution of a differential equation of order $m+1$.\\
In the basis associated with the $(23)$
coupling channel, we introduce
\begin{equation}
    v(z)=s(z)U \cdot G(z),
    \qquad
    s(z)=z^{-\hbar\alpha_0}
    (1-z)^{-\hbar\beta_m}.
\end{equation}
The vector $v(z)$ satisfies the differential system
\begin{equation}
    \frac{dv}{dz}
    =
    \hbar\left(
        \frac{R}{z}+\frac{S}{z-1}
    \right)v,
    \label{eq:y_basis_KZ}
\end{equation}
where
\begin{equation}
    R=UAU^T-\alpha_0 \mathds{1},
    \qquad
    S=B_d-\beta_m \mathds{1}.
\end{equation}
The matrix $S$ is diagonal, while $R$ is symmetric and
tridiagonal. We write its nonzero entries as
\begin{equation}
    R_{jj}=d_j,\qquad
    R_{j,j-1}=R_{j-1,j}=b_j,
\end{equation}
and denote the diagonal entries of $S$ by
\begin{equation}
    S_{jj}=\sigma_j.
\end{equation}
In particular, the $j$-th row of
\eqref{eq:y_basis_KZ} reads
\begin{equation}
    \frac{dv_j}{dz}
    =
    \hbar\left[
        \frac{b_jv_{j-1}+d_jv_j+b_{j+1}v_{j+1}}{z}
        +\frac{\sigma_jv_j}{z-1}
    \right].
    \label{eq:component_KZ}
\end{equation}
For convenience we mean $b_{m+1}=0$ and $b_0=0$ here. Note that for $j=1,\ldots,m$ the entries $b_j$ are nonzero. This relation can be solved recursively for
$v_{j-1}$:
\begin{equation}
    v_{j-1}
    =
    \frac{z}{\hbar b_j} \left( \frac{d}{dz}
    -\hbar\left(\frac{d_j}{z}+\frac{\sigma_j}{z-1}\right)\right)v_j
    -\frac{b_{j+1}}{b_j}v_{j+1}.
    \label{eq:reconstruction_recursion}
\end{equation}
We now want to express $\upsilon_0,\dots,\upsilon_{m-1}$ in terms of $\upsilon_m$. Let $y(z):=v_m(z)$ be the scalar unknown. Knowing $y$ is sufficient
to reconstruct all the remaining components. Introduce a sequence
of differential operators $\mathcal{P}_j$ by setting
\begin{equation}
    \mathcal{P}_m=1,\qquad
    \mathcal{P}_{m+1}=0,
\end{equation}
and defining them recursively, for $j=m,m-1,\ldots,1$,
through
\begin{equation}
    \begin{aligned}
        \mathcal{P}_{j-1}
        ={}&\frac{z}{\hbar b_j} \left( \frac{d}{dz}
    -\hbar\left(\frac{d_j}{z}+\frac{\sigma_j}{z-1}\right)\right)\circ \mathcal{P}_j
    -\frac{b_{j+1}}{b_j}\mathcal{P}_{j+1}.
    \end{aligned}
    \label{eq:Pj_recursion}
\end{equation}
Define
\begin{equation}
    \widehat{\mathcal P}:=
    \begin{pmatrix}\mathcal P_0\\\vdots\\\mathcal P_m\end{pmatrix},
    \qquad
    v(z)=\widehat{\mathcal P}[y](z):=
    \begin{pmatrix}\mathcal P_0y\\\vdots\\\mathcal P_my\end{pmatrix}.
    \label{eq:R_reconstruction}
\end{equation}
By construction, $\widehat{\mathcal P}[y]$ satisfies rows
$j=1,\ldots,m$ of \eqref{eq:y_basis_KZ} for any sufficiently
 differentiable $y$. Substituting it into the remaining row $j=0$
gives the scalar differential equation for $y(z)$:
\begin{equation}
    \frac{d}{dz}(\mathcal{P}_0y)
    =
    \hbar\left[
        \left(\frac{d_0}{z}
        +\frac{\sigma_0}{z-1}\right)\mathcal{P}_0y
        +\frac{b_1}{z}\mathcal{P}_1y
    \right].
    \label{eq:scalar_KZ_equation}
\end{equation}
For $m=0$ the term containing $b_1\mathcal P_1$ is omitted.
Since $\mathcal{P}_j$ has differential order $m-j$,
this equation is of order $m+1$.\\
Consequently, every solution $y(z)$ of
\eqref{eq:scalar_KZ_equation} determines a solution of
the original KZ equation through
\begin{equation}
        G(z)=s(z)^{-1}U^T\widehat{\mathcal P}[y](z).
    \label{eq:KZ_from_scalar}
\end{equation}
In this sense, the column-valued KZ system is
equivalent to a single scalar differential equation
of order $m+1$.\\
We now establish the connection between the scalar
differential equation \eqref{eq:scalar_KZ_equation}
and the Selberg-type integrals introduced by Mimachi.\\
Recall the identity
\begin{equation}
    I(z)
    =
    \sum_{i=0}^{m}l_i(z)\mathcal{F}_i(z),
    \label{eq:scalar_period_expansion_recalled}
\end{equation}
We now apply Theorem~\ref{thm:scalar_period_decomposition} with the
parameters \eqref{eq:representation_parameters}, or equivalently
\eqref{eq:XYZ_definition}--\eqref{eq:XYZ}. This gives
\begin{equation}
    I(z)
    =
    \sum_{i=0}^{m}
    \frac{
        z^i(1-z)^{m-i}(Y)_{m-i}
        \displaystyle\prod_{p=0}^{i-1}
        [1-\hbar(X+p)]
    }{
        \hbar^i(d+1)_m i!(m-i)!
    }
    F_i(z)
    \label{eq:scalar_period_GM_basis}
\end{equation}
where $d=y_0+w_0-x_0$ and $Y=-x_0-y_0-w_0-2m-1$ as in \eqref{eq:XYZ}.
At first sight, this expression appears to be singular as $\hbar\to0$, due to the factors $\hbar^{-i}$. However, this singularity is only apparent. We must to take the asymptotic behavior of $F_i(z)$ into account. By construction of the diagonal gauge transformation $D$~\eqref{eq:diagonal_gauge}, $F_i(z)$ contains a factor $\hbar^i$, which exactly cancels the corresponding denominator in each summand. All remaining factors in Theorem~\ref{thm:GM_KZ} are regular at $\hbar=0$: the other gauge transformations introduce no negative powers of $\hbar$, and the KZ solution admits a regular power-series expansion in $\hbar$. Therefore, the expression has a finite classical limit.\\
Combining it with the gauge transformation given by Theorem~\ref{thm:GM_KZ} we obtain
\begin{equation}
    I(z)
    =
    \frac{(Y)_m}{m!(d+1)_m}
    \boldsymbol{\xi}\, \boldsymbol{f}(z),
    \label{eq:scalar_l_f}
\end{equation}
Here $\boldsymbol\xi$ is a row vector and $\boldsymbol f$ is a
column vector, so their product is a scalar. Explicitly,
\begin{equation}
    \boldsymbol{f}(z)=s(z)Q\cdot E \cdot G(z),
    \qquad
    \xi_p=(-1)^p\binom{m}{p},
    \qquad p=0,\ldots,m.
\end{equation}
We next show
\begin{equation}
        \boldsymbol{\xi}QE
        =
        \frac{1}{U_{m0}} e_m^TU.
    \label{eq:ell_QE}
\end{equation}
Indeed, the explicit form of $N$~\eqref{eq:N_entries1}--\eqref{eq:N_entries3} gives $\boldsymbol{\xi}N=0$. Combining this identity with $W=Q^{-1}NQ$ and $E^{-1}WE=B-\beta_m\mathds{1}$, we find that $\boldsymbol{\xi}QE$ is the eigenvector of $B$ with eigenvalue $\beta_m$, and hence is proportional to $e_m^TU$. The proportionality coefficient is fixed by the zeroth component, yielding~\eqref{eq:ell_QE}.\\
Substituting~\eqref{eq:ell_QE} into
\eqref{eq:scalar_l_f}, we arrive at
\begin{equation}
        I(z)
        =
        \Lambda\,[s(z)UG(z)]_m,
        \qquad
        \Lambda=
        \frac{(Y)_m}{U_{m0}m!(d+1)_m}.
    \label{eq:Mimachi_KZ_scalar_identity}
\end{equation}
By the definition of $v(z)$, the right-hand side is
precisely $\Lambda v_m(z)$. Therefore,
\begin{equation}
        y(z)=\frac{1}{\Lambda}I(z).
    \label{eq:scalar_solution_Mimachi}
\end{equation}
In particular, every Selberg-type period associated
with an admissible loaded cycle satisfies the scalar
differential equation \eqref{eq:scalar_KZ_equation}.\\
This gives an explicit reconstruction of the full KZ
solution from a Mimachi integral:
\begin{equation}
        G(z)
        =
        \frac{1}{\Lambda s(z)}
        U^T\widehat{\mathcal P}[I](z).
    \label{eq:KZ_from_Mimachi_integral}
\end{equation}
Here the differential operators defining
$\widehat{\mathcal P}$ are those constructed in
\eqref{eq:Pj_recursion}.

\subsection{Solution normalized at $z=0$}\label{sec:sol-0}

We now assemble the column solutions into the canonical fundamental
matrix $G_0$. Recall the change of basis
\begin{equation}
    v(z)=s(z)UG(z),
    \qquad
    s(z)=z^{-\hbar\alpha_0}
    (1-z)^{-\hbar\beta_m},
\end{equation}
under which the KZ system becomes
\begin{equation}
    \frac{dv}{dz}
    =
    \hbar\left(
        \frac{R}{z}+\frac{S}{z-1}
    \right)v,
    \label{eq:v_system_normalization}
\end{equation}
Let $e_i$ be the $i$-th standard basis vector.
From the canonical normalization of $G_0$, we have
\begin{equation}
    G_0(z)e_i
    =
    z^{\hbar\alpha_i}
    \bigl(e_i+O(z)\bigr).
\end{equation}
Consequently,
\begin{align}
    v_i^{(0)}(z)
    &:=
    s(z)UG_0(z)e_i,\\
    \bigl(v_i^{(0)}(z)\bigr)_m
    &=
    U_{mi}
    z^{\hbar(\alpha_i-\alpha_0)}
    \bigl(1+O(z)\bigr).
\end{align}
Since
\begin{equation}
    \alpha_i-\alpha_0
    =
    x_i(x_i+1)-x_0(x_0+1)
    =
    i(2x_0+i+1),
\end{equation}
the last component has precisely the same local
exponent as the Mimachi integral $I_i(z)$~\eqref{eq:characteristic_exponents1}.\\
We have already established that the scalar Mimachi
integrals satisfy the scalar differential equation
obtained from the last component of
\eqref{eq:v_system_normalization}. By uniqueness of
the local solution, comparison
of the leading coefficients gives
\begin{equation}
        y_i^{(0)}(z)
        :=
        \bigl(s(z)UG_0(z)e_i\bigr)_m
        =
        \frac{U_{mi}}{L_i}I_i(z).
    \label{eq:y0_normalization}
\end{equation}
We can now reconstruct all components of the
corresponding vector solution using the differential
operators $\mathcal{P}_j$ introduced above.
Let
\begin{equation}
    \mathscr{R}^{(0)}(z)
    :=
    \left(
        \widehat{\mathcal P}[y_0^{(0)}](z),
        \ldots,
        \widehat{\mathcal P}[y_m^{(0)}](z)
    \right),
\end{equation}
Since $v=\widehat{\mathcal P}[y]$ and $G=s^{-1}U^Tv$,
we obtain the first canonical fundamental matrix:
\begin{equation}
        G_0(z)
        =
        s(z)^{-1}U^T
        \mathscr{R}^{(0)}(z).
    \label{eq:G0_from_Mimachi}
\end{equation}
By construction, this matrix satisfies
\begin{equation}
    G_0(z)
    =
    \bigl(1+O(z)\bigr)z^{\hbar A},
\end{equation}
and is therefore normalized at $z=0$.

\subsection{Solution normalized at $z=1$}\label{sec:sol-1}

At $z=1$ the residue $B$ in the original KZ basis is generally
not diagonal. Right multiplication of $G_1$ by $U^T$ selects its
columns with definite $B$-exponents; left multiplication by $sU$
then gives the system with diagonal residue $S$.\\
Put
\begin{equation}
    t=1-z.
\end{equation}
\begin{equation}
    v^{(1)}(t)
    :=
    s(1-t)UG_1(1-t)U^T.
\end{equation}
The differential equation in the variable $t$ is
\begin{equation}
    \frac{dv}{dt}
    =
    \hbar\left(
        \frac{S}{t}
        -\frac{R}{1-t}
    \right)v.
    \label{eq:v_t_system}
\end{equation}
Write
\begin{equation}
    S=\operatorname{diag}(\sigma_0,\ldots,\sigma_m),
    \qquad
    \sigma_j=\beta_j-\beta_m,
\end{equation}
and denote the matrix elements of the tridiagonal
matrix $R$ by
\begin{equation}
    R_{jj}=d_j,
    \qquad
    R_{j,j-1}=R_{j-1,j}=b_j.
\end{equation}
We consider the Frobenius solution corresponding
to the $j$-th eigenvector of $S$:
\begin{equation}
    v^{(1,j)}(t)
    =
    t^{\hbar \sigma_j}
    \sum_{n=0}^{\infty}c_n^{(j)}t^n,
    \qquad  
    c_0^{(j)}=e_j.
    \label{eq:Frobenius_at_one}
\end{equation}
Substitution into \eqref{eq:v_t_system} yields the
recurrence
\begin{equation}
    \left[
        n\mathds{1}
        +\hbar(\sigma_j\mathds{1}-S)
    \right]c_n^{(j)}
    =
    -\hbar R
    \sum_{a=0}^{n-1}c_a^{(j)},
    \qquad n\geq1.
    \label{eq:Frobenius_recurrence_one}
\end{equation}
Since $R$ is tridiagonal, induction in $n$ gives
\begin{equation}
    [c_n^{(j)}]_i=0
    \qquad\qquad
    |i-j|>n.
\end{equation}
Let $k=m-j$. In the following recurrence write
$c_{i,n}:=[c_n^{(j)}]_i$ for the fixed column $j$. At the first
possible order $n=s$ in component $i=j+s$, only the adjacent entry
$b_{j+s}$ contributes. Thus, for $s=1,\ldots,k$, we obtain
\begin{equation}
    c_{j+s,s}
    =
    -\frac{\hbar b_{j+s}}
    {s[1-\hbar(2y_j+s+1)]}
    c_{j+s-1,s-1}.
\end{equation}
Iterating this relation from $s=1$ to $s=k$,
we find that the first nonzero coefficient in the
last component is
\begin{equation}
    \kappa_k
    =
    \frac{
        (-\hbar)^k
        \displaystyle\prod_{\ell=m-k+1}^{m}b_\ell
    }{
        k!\displaystyle\prod_{s=1}^{k}
        [1-\hbar(2y_+-2k+s+1)]
    },
    \qquad
    0\leq k\leq m,
    \qquad
    \kappa_0=1.
    \label{eq:kappa_general}
\end{equation}
Consequently,
\begin{equation}
    \bigl(v^{(1,m-k)}(t)\bigr)_m
    =
    \kappa_k
    t^{k-\hbar k(2y_++1-k)}
    \bigl(1+O(t)\bigr).
    \label{eq:last_component_asymptotic_one}
\end{equation}
Comparing this expression with the Mimachi
asymptotics \eqref{eq:local_asymptotics}, and using
the uniqueness of the corresponding local scalar
solution, we obtain
\begin{equation}
        y_j^{(1)}(z)
        :=
        \bigl(
            s(z)UG_1(z)U^Te_j
        \bigr)_m
        =
        \frac{\kappa_{m-j}}{M_{m-j}}
        J_{m-j}(z).
    \label{eq:y1_normalization}
\end{equation}
We now reconstruct the remaining components using
the same differential operators $\mathcal{P}_j$ from
\eqref{eq:Pj_recursion}. Define the matrix of reconstructed columns
\begin{equation}
\mathscr R^{(1)}(z)=\bigl(\widehat{\mathcal P}[y_0^{(1)}](z),\ldots,
\widehat{\mathcal P}[y_m^{(1)}](z)\bigr).
\end{equation}
The superscript labels the local basis, not a new differential operator.
Since $v^{(1)}=sUG_1U^T$, we finally obtain
\begin{equation}
        G_1(z)
        =
        s(z)^{-1}U^T
        \mathscr{R}^{(1)}(z)U.
    \label{eq:G1_from_Mimachi}
\end{equation}

\subsection{Associator}\label{sec:assoc}

The two canonical fundamental matrices are given by
\eqref{eq:G0_from_Mimachi} and \eqref{eq:G1_from_Mimachi}. Therefore
\begin{equation}\label{eq:connection-matrix}
 \Phi_{\mathrm{KZ}}=G_1^{-1}G_0
 =U^T(\mathscr R^{(1)})^{-1}\mathscr R^{(0)}.
\end{equation}
The scalar connection formula \eqref{eq:Mimachi_connection}, together
with \eqref{eq:y0_normalization} and \eqref{eq:y1_normalization}, yields
\begin{equation}\label{eq:scalar-connection}
 y_i^{(0)}=\sum_{k=0}^m
 \frac{U_{mi}M_k}{L_i\kappa_k}p_{ik}\,y_{m-k}^{(1)}.
\end{equation}
Applying the same linear column operator $\widehat{\mathcal P}$ to both sides of~\eqref{eq:scalar-connection}, we obtain the corresponding relation between the columns of $\mathscr R^{(0)}$ and $\mathscr R^{(1)}$. Combining this relation with~\eqref{eq:connection-matrix}, we arrive at the main result of this section.

\begin{theorem}[Explicit expression for the KZ associator]\label{thm:explicit-KZ}
For any admissible quadruple of finite-dimensional irreducible
representations of $\mathfrak{sl}_2$ and for sufficiently small generic $\hbar$, the matrix elements of the product of the classical Racah matrix $U$ and the KZ associator $\Phi_\mathrm{KZ}$ are given by
\begin{equation}
    (U\Phi_{\mathrm{KZ}})_{m-k,i}
    =
    \frac{U_{mi}M_k}{L_i\kappa_k}\,p_{ik},
    \qquad 0\leq i,k\leq m.
\end{equation}
Here $p_{ik}$ are the connection coefficients of the
Selberg-type integrals given by Mimachi's formula
\eqref{eq:mimachi-connection-coefficient}, while
$L_i$, $M_k$, and $\kappa_k$ are the corresponding
normalization coefficients defined by~\eqref{eq:Selberg_normalizations1},\eqref{eq:Selberg_normalizations2} and~\eqref{eq:kappa_general}. This formula
provides an explicit computation of the KZ associator for arbitrary finite-dimensional representations of $\mathfrak{sl}_2$.
\end{theorem}

\section{Proof of \(U_q=U(\Phi_\mathrm{KZ})_{\mathbb{Q}}\)}\label{sec:main}
In this section we use the quantum-group convention
$q=e^{\pi\mathrm{i}\hbar}$. Thus the base of the basic hypergeometric
series in \eqref{eq:mimachi-connection-coefficient}, where $q$ denoted
$e^{\pi\mathrm{i}g}$, is written here as $q^2$ since $g=2\hbar$.
Define
\begin{equation}
[n]_q=\frac{q^n-q^{-n}}{q-q^{-1}}
     =\frac{\sin(\pi n\hbar)}{\sin(\pi\hbar)},\qquad
[u]_{q,n}=\prod_{\ell=0}^{n-1}[u+\ell]_q,\qquad
[n]_q!=[1]_{q,n}.
\end{equation}
By Theorem~\ref{thm:explicit-KZ}, the matrix elements of the KZ associator can be expressed in terms of gamma functions and elementary functions. To rationalize the associator, we first use the functional equation of the gamma function to rewrite all gamma factors in terms of elementary factors and functions of the form $\Gamma(1+z)$. We denote the rationalization of $F$ by $(F)_{\mathbb Q}$ and apply the following replacement to each such gamma factor:
\begin{equation}
(\Gamma(1+z))_{\mathbb{Q}}
=\left(\frac{\pi z}{\sin(\pi z)}\right)^{1/2},
\label{eq:rationalization_def}
\end{equation}
Thus
\begin{equation}
    (\Gamma(1+n\hbar))_{\mathbb{Q}}
=
\left(\frac{\pi\hbar}{\sin(\pi\hbar)}\right)^{1/2}
\left(\frac{n}{[n]_q}\right)^{1/2}.
\end{equation}
Set
\[
\Xi=2-2m-X-Y-Z=1-x_0+y_0+w_0.
\]
Since \(g/2=\hbar\) and
\(-a-b-c-(m-1)g-1=\hbar\Xi\), the two Selberg products are
\begin{align*}
L_i
&=m!\,\mathcal S_i(\hbar X,1+\hbar Z;\hbar) \,
       \mathcal S_{m-i}(\hbar\Xi,1+\hbar Y;\hbar),\\
M_k
&=m!\,\mathcal S_k(1+\hbar Y,1+\hbar Z;\hbar) \, \mathcal S_{m-k}(\hbar\Xi,\hbar X;\hbar).
\end{align*}
Collect the factors arising from the ratios of ordinary numbers
to \(q\)-numbers in a Selberg product of length \(n\) into
\begin{equation}
    \mathcal{N}_n(u,v;q)=
\prod_{\ell=0}^{n-1}
\left(
\frac{(u+\ell)(v+\ell)(\ell+1)[u+v+n+\ell-1]_q}
     {[u+\ell]_q[v+\ell]_q[\ell+1]_q(u+v+n+\ell-1)}
\right)^{1/2},
\qquad \mathcal{N}_0=1.
\end{equation}

\begin{align}
(L_i)_{\mathbb{Q}}
&=\binom mi
\left(\frac{\pi\hbar}{\sin(\pi\hbar)}\right)^{m/2}
\frac{\mathcal{N}_i(X,Z;q)\mathcal{N}_{m-i}(\Xi,Y;q)}
     {\hbar^m(X)_i(\Xi)_{m-i}},\\
(M_k)_{\mathbb{Q}}
&=\binom mk
\left(\frac{\pi\hbar}{\sin(\pi\hbar)}\right)^{m/2}
\frac{(X+\Xi+m-k-1)_{m-k}}
     {\hbar^{m-k}(\Xi)_{m-k}(X)_{m-k}}\cdot
\frac{\mathcal{N}_k(Y,Z;q)\mathcal{N}_{m-k}(\Xi,X;q)}
     {\displaystyle\prod_{\ell=0}^{k-1}
      \bigl(1+\hbar(Y+Z+k+\ell-1)\bigr)}.
\end{align}
Using \(Y+Z=-2y_+\) and \(r=k-\ell\), the last denominator
is the product \(\prod_{r=1}^k(1-\hbar(2y_+-2k+r+1))\)
in the denominator of \(\kappa_k\). 
\begin{equation}
\begin{aligned}
\frac{(M_k)_{\mathbb{Q}}}{(L_i)_{\mathbb{Q}}\kappa_k}
&=
\frac{(-1)^k i!(m-i)!}
     {(m-k)!\displaystyle\prod_{\ell=m-k+1}^m b_\ell}
\frac{(X)_i(\Xi)_{m-i}(X+\Xi+m-k-1)_{m-k}}
     {(\Xi)_{m-k}(X)_{m-k}}\cdot
\frac{\mathcal{N}_k(Y,Z;q)\mathcal{N}_{m-k}(\Xi,X;q)}
     {\mathcal{N}_i(X,Z;q)\mathcal{N}_{m-i}(\Xi,Y;q)}.
\end{aligned}
\label{eq:rationalized-selberg-ratio}
\end{equation}
The rationalized version of our formula is therefore
\begin{equation}
\bigl(U(\Phi_\mathrm{KZ})_{\mathbb{Q}}\bigr)_{m-k,i}
=
U_{mi}\frac{(M_k)_{\mathbb{Q}}}{(L_i)_{\mathbb{Q}}\kappa_k}\,p_{ik}.
\label{eq:rationalized-associator-hypergeometric}
\end{equation}

\paragraph{Mimachi's connection coefficient.}
We specialize the connection coefficient $p_{ik}$ in
\eqref{eq:mimachi-connection-coefficient} to
$a=\hbar X-1$, $b=\hbar Y$, $c=\hbar Z$, $g=2\hbar$.
Denote the terminating ${}_4\phi_3$ factor of that formula by
$\mathcal W_{ik}(q)$ in the quantum-group convention:
\begin{equation}
\mathcal W_{ik}(q)
=
{}_4\phi_3\!\left(
\begin{matrix}
q^{-2i},&q^{2(X+Z+i-1)},&q^{-2k},&q^{2(Y+Z+k-1)}\\
q^{2Z},&q^{-2m},&q^{2(1-m-\Xi)}
\end{matrix}
\,;\,q^2,q^2
\right).
\label{eq:W_racah_series}
\end{equation}
To convert the prefactor of \eqref{eq:mimachi-connection-coefficient}
(outside the ${}_4\phi_3$) to $q$-numbers, use
\[
(q^{2u};q^2)_n=(-1)^n(q-q^{-1})^n
q^{nu+n(n-1)/2}[u]_{q,n}.
\]
After that we have:
\begin{equation}
p_{ik}
=
\frac{[m]_q!}{[i]_q![m-i]_q!}
\frac{[\Xi+m-i]_{q,i}[Z]_{q,k}[X]_{q,m-k}}
     {[X]_{q,i}[X+\Xi+m-k-1]_{q,m-k}[2y_{m-k}+2]_{q,k}}
\,\mathcal W_{ik}(q).
\label{eq:mimachi-specialized}
\end{equation}
For a  \({}_4\phi_3\) with base \(q^2\)
and parameter \(q^{-2k}\), the balance condition is
\(rst=uvwq^{2(1-k)}\). We use the following Sears transformation
\begin{equation}
\begin{aligned}
    {}_4\phi_3\!\left(
    \begin{matrix}q^{-2k},u,v,w\\ r,s,t\end{matrix}
    \,;\,q^2,q^2
    \right)
    &=
    u^k\frac{(s/u,t/u;q^2)_k}{(s,t;q^2)_k}
    \\[-2pt]
    &\quad{}
    {}_4\phi_3\!\left(
    \begin{matrix}
    q^{-2k},u,r/v,r/w\\
    r,uq^{2(1-k)}/s,uq^{2(1-k)}/t
    \end{matrix}
    \,;\,q^2,q^2
    \right).
\end{aligned}
\end{equation}

\paragraph{The Kirillov--Reshetikhin formula.}
Using the tetrahedral and q-Regge symmetries~\cite{KirillovReshetikhin1989} of the $6j$-symbol preserving the intermediate spins, we choose the following spin labels:
\begin{equation}
    \begin{gathered}
\mathsf{a}=x_0+\frac m2,\qquad \mathsf{b}=\frac m2,\qquad
\mathsf{c}=w_0+\frac m2,\qquad \mathsf{d}=y_0+\frac m2,\\
\mathsf{e}=x_0+i,\qquad \mathsf{f}=y_+-k=y_0+m-k.
\end{gathered}
\end{equation}
Theorem~5.1 of \cite{KirillovReshetikhin1989} gives the following
hypergeometric expression for the Racah--Wigner quantum $6j$-symbol:
\begin{equation}
\begin{gathered}
\begin{Bmatrix}\mathsf{a}&\mathsf{b}&\mathsf{e}\\\mathsf{d}&\mathsf{c}&\mathsf{f}\end{Bmatrix}^{\mathrm{RW}}_q
=
\Delta_q(\mathsf{a},\mathsf{b},\mathsf{e})\Delta_q(\mathsf{c},\mathsf{d},\mathsf{e})
\Delta_q(\mathsf{a},\mathsf{c},\mathsf{f})\Delta_q(\mathsf{b},\mathsf{d},\mathsf{f})\\
\times
\frac{(-1)^{\mathsf{a}+\mathsf{b}+\mathsf{c}+\mathsf{d}}[\mathsf{a}+\mathsf{b}+\mathsf{c}+\mathsf{d}+1]_q!}
     {[\mathsf{a}+\mathsf{b}-\mathsf{e}]_q![\mathsf{c}+\mathsf{d}-\mathsf{e}]_q![\mathsf{a}+\mathsf{c}-\mathsf{f}]_q![\mathsf{b}+\mathsf{d}-\mathsf{f}]_q!}\cdot \frac{1}{[\mathsf{e}+\mathsf{f}-\mathsf{c}-\mathsf{b}]_q![\mathsf{e}+\mathsf{f}-\mathsf{a}-\mathsf{d}]_q!}\times
\\
\times
{}_4\phi_3\!\left(
\begin{matrix}
q^{2(\mathsf{e}-\mathsf{a}-\mathsf{b})},&q^{2(\mathsf{e}-\mathsf{c}-\mathsf{d})},&q^{2(\mathsf{f}-\mathsf{a}-\mathsf{c})},&q^{2(\mathsf{f}-\mathsf{b}-\mathsf{d})}\\
q^{-2(\mathsf{a}+\mathsf{b}+\mathsf{c}+\mathsf{d}+1)},&q^{2(\mathsf{e}+\mathsf{f}-\mathsf{c}-\mathsf{b}+1)},&q^{2(\mathsf{e}+\mathsf{f}-\mathsf{a}-\mathsf{d}+1)}
\end{matrix}
\,;\,q^2,q^2
\right),
\end{gathered}
\label{eq:kr-remark-explicit}
\end{equation}
where
\[
\Delta_q(u,v,w)^2
=\frac{[u+v-w]_q![u-v+w]_q![-u+v+w]_q!}
       {[u+v+w+1]_q!}.
\]
In the factorial form of the $6j$-symbol in~\eqref{eq:kr-remark-explicit}, the sum runs over all integers for which the arguments of all $q$-factorials in the summand are non-negative integers.
The substitution of the six labels gives
\begin{equation}
\begin{gathered}
\begin{Bmatrix}\mathsf{a}&\mathsf{b}&\mathsf{e}\\\mathsf{d}&\mathsf{c}&\mathsf{f}\end{Bmatrix}^{\mathrm{RW}}_q
=
\Delta_q(\mathsf{a},\mathsf{b},\mathsf{e})\Delta_q(\mathsf{c},\mathsf{d},\mathsf{e})
\Delta_q(\mathsf{a},\mathsf{c},\mathsf{f})\Delta_q(\mathsf{b},\mathsf{d},\mathsf{f})\\
\times
\frac{(-1)^{-Y-1}[-Y]_q!}
     {[m-i]_q![m+\Xi-1-i]_q![Z+k-1]_q![k]_q!}\cdot
\frac{1}{[X+i-k-1]_q![i-k]_q!}
\\
\times
{}_4\phi_3\!\left(
\begin{matrix}
q^{-2k},&q^{2(i-m)},&q^{2(i-m+1-\Xi)},&q^{2(1-Z-k)}\\
q^{2(X+i-k)},&q^{2Y},&q^{2(i-k+1)}
\end{matrix}
\,;\,q^2,q^2
\right).
\end{gathered}
\label{eq:kr-substituted}
\end{equation}
Note that for $i<k$, the factor $1/[i-k]_q!$ is set to zero according to the standard $q$-gamma function convention.\\
First keep \(u=q^{2(i-m)}\) and \(r=q^{2(X+i-k)}\). This gives
\begin{equation}
\begin{gathered}
{}_4\phi_3\!\left(
\begin{matrix}
q^{-2k},&q^{2(i-m)},&q^{2(i-m+1-\Xi)},&q^{2(1-Z-k)}\\
q^{2(X+i-k)},&q^{2Y},&q^{2(i-k+1)}
\end{matrix}
\,;\,q^2,q^2
\right)\\
\xrightarrow{\text{Sears}}\quad
q^{2k(i-m)}
\frac{(q^{2(Y-i+m)},q^{2(m-k+1)};q^2)_k}
     {(q^{2Y},q^{2(i-k+1)};q^2)_k}
\\
\times
{}_4\phi_3\!\left(
\begin{matrix}
q^{-2k},&q^{2(i-m)},&q^{2(X+Z+i-1)},&q^{2(X+m+\Xi-1-k)}\\
q^{2(X+i-k)},&q^{2(i-m+1-k-Y)},&q^{-2m}
\end{matrix}
\,;\,q^2,q^2
\right).
\end{gathered}
\end{equation}
Next, reorder the parameters of this last series so that
\(u=q^{2(X+Z+i-1)}\) and \(r=q^{-2m}\). Using
\(X+Y+Z=2-2m-\Xi\), the second application is
\begin{equation}
\begin{gathered}
{}_4\phi_3\!\left(
\begin{matrix}
q^{-2k},&q^{2(X+Z+i-1)},&q^{2(i-m)},&q^{2(X+m+\Xi-1-k)}\\
q^{-2m},&q^{2(X+i-k)},&q^{2(i-m+1-k-Y)}
\end{matrix}
\,;\,q^2,q^2
\right)\\
\xrightarrow{\text{Sears}}\quad
q^{2k(X+Z+i-1)}
\frac{(q^{2(1-Z-k)},q^{2(m+\Xi-k)};q^2)_k}
     {(q^{2(X+i-k)},q^{2(i-m+1-k-Y)};q^2)_k}
\\
\times
{}_4\phi_3\!\left(
\begin{matrix}
q^{-2k},&q^{2(X+Z+i-1)},&q^{-2i},&q^{2(Y+Z+k-1)}\\
q^{-2m},&q^{2Z},&q^{2(1-m-\Xi)}
\end{matrix}
\,;\,q^2,q^2
\right).
\end{gathered}
\end{equation}
Converting the two Sears multipliers to \(q\)-factorials
and multiplying by the factorial ratio in \eqref{eq:kr-substituted}
gives
\begin{equation}
\begin{gathered}
\begin{Bmatrix}\mathsf{a}&\mathsf{b}&\mathsf{e}\\\mathsf{d}&\mathsf{c}&\mathsf{f}\end{Bmatrix}^{\mathrm{RW}}_q
=
(-1)^{k-Y-1}\Delta_q(\mathsf{a},\mathsf{b},\mathsf{e})\Delta_q(\mathsf{c},\mathsf{d},\mathsf{e})
\Delta_q(\mathsf{a},\mathsf{c},\mathsf{f})\Delta_q(\mathsf{b},\mathsf{d},\mathsf{f})
\\
\times
\frac{[m]_q![m+\Xi-1]_q![-Y-k]_q!}
     {[Z-1]_q![m-i]_q![m+\Xi-1-i]_q![i]_q![X+i-1]_q!}\cdot
\frac{\mathcal W_{ik}(q)}
     {[k]_q![m-k]_q![m+\Xi-k-1]_q!}.
\end{gathered}
\label{eq:kr-after-sears}
\end{equation}
In the Selberg ratio \eqref{eq:rationalized-selberg-ratio}, the
products defining \(\mathcal{N}\) give
\[
\begin{aligned}
\frac{\mathcal{N}_k(Y,Z;q)\mathcal{N}_{m-k}(\Xi,X;q)}
     {\mathcal{N}_i(X,Z;q)\mathcal{N}_{m-i}(\Xi,Y;q)}
&=
\sqrt{\frac{[2\mathsf{e}+1]_q}{[2\mathsf{f}+1]_q}}\,
\frac{\Delta_q(\mathsf{a},\mathsf{b},\mathsf{e})\Delta_q(\mathsf{c},\mathsf{d},\mathsf{e})}
     {\Delta_q(\mathsf{a},\mathsf{c},\mathsf{f})\Delta_q(\mathsf{b},\mathsf{d},\mathsf{f})}\cdot
\sqrt{\frac{2\mathsf{f}+1}{2\mathsf{e}+1}}\,
\frac{\Delta_1(\mathsf{a},\mathsf{c},\mathsf{f})\Delta_1(\mathsf{b},\mathsf{d},\mathsf{f})}
     {\Delta_1(\mathsf{a},\mathsf{b},\mathsf{e})\Delta_1(\mathsf{c},\mathsf{d},\mathsf{e})}.
\end{aligned}
\]
Collecting the $q$-dependent factors and comparing~\eqref{eq:rationalized-selberg-ratio} with~\eqref{eq:kr-after-sears}, we recover the quantum Racah matrix element:

\begin{equation}
\bigl(U(\Phi_\mathrm{KZ})_{\mathbb{Q}}\bigr)_{m-k,i}
=
C_{ik}(U_q)_{m-k,i},\label{eq:comparison}
\end{equation}
\begin{equation}\label{eq:quantum-phase}
    (U_q)_{m-k,i}=(-1)^{\mathsf a+\mathsf b+\mathsf c+\mathsf d}\sqrt{[2\mathsf e+1]_q[2\mathsf f+1]_q}\begin{Bmatrix}\mathsf{a}&\mathsf{b}&\mathsf{e}\\\mathsf{d}&\mathsf{c}&\mathsf{f}\end{Bmatrix}^{\mathrm{RW}}_q,
\end{equation}
where $U_q$ is taken in the Kirillov--Reshetikhin phase convention. We fix the phase convention for the classical Racah matrix $U$ by taking the classical limit of~\eqref{eq:quantum-phase}, so that
\[
 U=\lim_{q\to1}U_q.
\]
The factors $C_{ik}$ are independent of $q$. A direct computation shows that $C_{ik}=1$ for all $0\leq i,k\leq m$. For nonzero entries of the classical Racah matrix, this also follows from the classical limit $q\to1$. Indeed, in this limit, the rationalized KZ associator tends to the identity matrix and $U_q$ tends to $U$. Thus, \eqref{eq:comparison} reduces to
\[
 U_{m-k,i}=C_{ik}U_{m-k,i},
\]
which implies $C_{ik}=1$ whenever $U_{m-k,i}\neq0$.\\
We have thus established the following relation between
the rationalized KZ associator and the quantum Racah matrix.

\begin{theorem}[Relation between the KZ associator and the quantum Racah matrix]\leavevmode\\
For any admissible quadruple of finite-dimensional irreducible
representations of $\mathfrak{sl}_2$ and for sufficiently small generic $\hbar$, let
$q=e^{\pi\mathrm{i}\hbar}$ and let
$(\Phi_{\mathrm{KZ}})_{\mathbb Q}$ be the rationalized
associator defined by~\eqref{eq:rationalization_def}. Then
\begin{equation}
    U(\Phi_{\mathrm{KZ}})_{\mathbb Q}=U_q,
\end{equation}
where $U_q$ is the quantum Racah matrix.
\end{theorem}

\noindent\textbf{Remark.} In this paper, we do not prove that the rationalized KZ associator satisfies the defining relations of a Drinfeld associator. This question will be addressed in a separate paper.

\section*{Acknowledgments}

The work was funded within the state assignment of the NRC Kurchatov Institute.\\
We acknowledge the assistance of ChatGPT in identifying relevant literature, performing minor computations, and cross-checking some of our expressions. All results were verified by the authors, who take full responsibility for the content.

\appendix

\section{$W$ vs $B$ connection}\label{sec:A}
\begin{lemma}
Let $W=Q^{-1}NQ$ and $B=U^{\mathsf T}B_dU$ from Section \refeq{sec:GM_to_KZ}, where $B_d=\operatorname{diag}(\beta_0,\ldots,\beta_m)$ with eigenvalues \eqref{eq:B_diag}.
Then $W$ is tridiagonal, i.e.,
\[
 W_{ij}=0\qquad\text{for } |i-j|>1,
\]
and its entries satisfy the following relations:
\begin{align}
W_{jj}=B_{jj}-\beta_m, \quad 0\le j\le m,\\
W_{j-1,j}W_{j,j-1}=B_{j,j-1}^{\,2}, \quad 1\le j\le m.
\end{align}
\end{lemma}

\paragraph{Proof}

Put $\Xi=2-2m-X-Y-Z$ and $\lambda(k)=\beta_{m-k}-\beta_m
=k(k+Y+Z-1)$. The classical $6j$-symbols are Racah polynomials up to
nonzero row and column factors:
\begin{equation}
\label{Racahpol}
 U_{m-k,j}=\rho_k\sigma_j R_j(k),\quad
 R_j(k)={}_4F_3\!\left(\begin{matrix}
 -j,\ j+X+Z-1,\ -k,\ k+Y+Z-1\\
 Z,\ -m,\ 1-m-\Xi
 \end{matrix};1\right).
\end{equation}
The standard three-term recurrence for this normalization is~\cite{askey1979set,rao1987racah}
\begin{equation}\label{eq:rec}
 \lambda(k)R_j(k)
 =\mathcal A_j R_{j+1}(k)
 -(\mathcal A_j+\mathcal C_j)R_j(k)
 +\mathcal C_jR_{j-1}(k),
\end{equation}
where
\begin{align*}
 \mathcal A_j&=
 \frac{(j+Z)(j+X+Z-1)(j-m+1-\Xi)(j-m)}
 {(2j+X+Z-1)(2j+X+Z)},\\[2pt]
 \mathcal C_j&=
 \frac{j(j+X-1)(j+X+Z+m-1)(j+X+Z+m+\Xi-2)}
 {(2j+X+Z-2)(2j+X+Z-1)},
\end{align*}
with $\mathcal C_0=\mathcal A_m=0$.\\
Let us write $B_dU=UB$ in components
\begin{equation}
\beta_{m-k}U_{m-k,j}
=
\sum_{\ell=0}^{m}U_{m-k,\ell}B_{\ell j},
\end{equation}
then substitute \eqref{Racahpol} and subtract $\beta_mU_{m-k,j}$:
\begin{equation}
(\beta_{m-k}-\beta_m)\, \sigma_j \, R_j(k)
=
\sum_{\ell=0}^{m}
\sigma_{\ell} R_{\ell}(k) \, (B_{\ell j}-\beta_m\delta_{\ell j}).
\end{equation}
Apply the three-term reccurence to the LHS of the last equation 
\begin{equation}
\sigma_j \cdot \Big( \mathcal A_j R_{j+1}(k)
 -(\mathcal A_j+\mathcal C_j)R_j(k)
 +\mathcal C_jR_{j-1}(k) \Big)
=
\sum_{\ell=0}^{m}
\sigma_{\ell} R_{\ell}(k) \, (B_{\ell j}-\beta_m\delta_{\ell j})
\end{equation}
and use the fact that polynomials $R_0(k),\ldots,R_m(k)$ are linearly independent on the $m+1$ distinct nodes $\lambda(k)$. Therefore the diagonal and the products of opposite off-diagonal entries are
\begin{equation}\label{eq:Bentries}
 B_{jj}-\beta_m=-(\mathcal A_j+\mathcal C_j),\qquad
 B_{j,j-1}^{\,2}=\mathcal A_{j-1}\mathcal C_j.
\end{equation}
Here the second identity uses $B=B^{\mathsf T}$, so the unknown
normalizations $\sigma_j$ cancel.\\
On the other hand, substitution of \eqref{eq:L_entries}--\eqref{eq:Q_matrix} into $W=Q^{-1}NQ$,
using $Y=2-2m-X-Z-\Xi$, gives
\[
 W_{jj}=-(\mathcal A_j+\mathcal C_j),\qquad
 W_{j,j-1}=j(Z+j-1),\qquad
 W_{j-1,j}=\frac{\mathcal A_{j-1}\mathcal C_j}{j(Z+j-1)}.
\]
The same substitution gives $W_{ij}=0$ for $|i-j|>1$, proving that $W$ is tridiagonal. Comparison with~\eqref{eq:Bentries} proves the two remaining identities.


\printbibliography

@inproceedings{mimachi2013connection,
  title={The connection problem associated with a Selberg type integral and the q-Racah polynomials.},
  author={Mimachi, K.},
  booktitle={Forum Mathematicum},
  volume={25},
  number={6},
  pages={1127},
  year={2013}
}

@article{lanina2026connection,
  title={On connection between associators and 6j-symbols},
  author={Lanina, E. and Novokhatnii, A. and Sleptsov, A. and Stepanov, R.},
  journal={arXiv preprint arXiv:2610.08044},
  year={2026}
}

@article{drinfeld1990,
  title={Quasi-Hopf algebras},
  author={V. Drinfeld},
  year={1990},
  journal={Leningrad Math. J.}
}

@article{drinfeld1991,
  title={On quasitriangular quasi-Hopf algebras and a group closely connected with $\mathrm{Gal}(\overline{\mathbb{Q}}/\mathbb{Q})$},
  author={V. Drinfeld},
  year={1991},
  journal={Leningrad Math. J.}
}

@article{knizhnikzamolodchikov1984,
  title={Current Algebra and Wess-Zumino Model in Two Dimensions},
  author={V. Knizhnik and A. Zamolodchikov},
  year={1984},
  journal={Nucl. Phys. B},
  volume={247},
  pages={83--103}
}

@article{CS,
	author = "Chern, S.-S. and Simons, J.",
	title = "{Characteristic forms and geometric invariants}",
	doi = "",
	journal = "Annals Math.",
	volume = "99",
	pages = "48--69",
	year = "1974"
}

@article{Witten,
	title={Quantum field theory and the Jones polynomial},
	author={Witten, E.},
	journal={Communications in mathematical physics},
	volume={121},
	number={3},
	pages={351--399},
	year={1989},
	publisher={Springer}
}

@article{broedel2014all,
  title={All order $\alpha'$-expansion of superstring trees from the Drinfeld associator},
  author={Broedel, J. and Schlotterer, O. and Stieberger, S. and Terasoma, T.},
  journal={Physical Review D},
  volume={89},
  number={6},
  pages={066014},
  year={2014},
  publisher={APS}
}

@article{hennlectures2015,
	title={Lectures on differential equations for Feynman integrals},
	author={J. Henn},
	year={2015},
	journal={J. Phys. A}
}

@article{furusho2011double,
	title={Double shuffle relation for associators},
	author={Furusho, H.},
	journal={Annals of mathematics},
	pages={341--360},
	year={2011},
	publisher={JSTOR}
}

@article{brown2014motivic,
	title={Motivic periods and the projective line minus three points},
	author={Brown, F.},
	journal={arXiv preprint arXiv:1407.5165},
	year={2014}
}

@article{kontsevich2003deformation,
	title={Deformation quantization of Poisson manifolds},
	author={Kontsevich, M.},
	journal={Letters in Mathematical Physics},
	volume={66},
	number={3},
	pages={157--216},
	year={2003},
	publisher={Springer}
}

@article{tamarkin1998another,
	title={Another proof of M. Kontsevich formality theorem},
	author={Tamarkin, D.},
	journal={arXiv preprint math/9803025},
	year={1998}
}

@article{tamarkin1998formality,
	title={Formality of chain operad of small squares},
	author={Tamarkin, D.},
	journal={arXiv preprint math/9809164},
	year={1998}
}

@book{Messiah1999,
	author = {Messiah, A.},
	title = {Quantum Mechanics: Two Volumes Bound as One},
	publisher = {Dover Publications},
	address = {Mineola, NY},
	year = {1999},
	isbn = {9780486409245},
	note = {Vol. II, Chapter XIII, Section 29}
}

@book{Sobelman1972,
	author = {Sobel'man, I.},
	title = {Introduction to the Theory of Atomic Spectra},
	publisher = {Pergamon Press},
	address = {Oxford},
	year = {1972},
	isbn = {9780080161662},
	note = {Originally published in Russian as Vvedenie v teoriyu atomnykh spektrov, Fizmatlit, Moscow, 1963}
}

@article{TuraevViro1992,
	author = {Turaev, V. and Viro, O.},
	title = {State sum invariants of 3-manifolds and quantum {$6j$}-symbols},
	journal = {Topology},
	volume = {31},
	number = {4},
	pages = {865--902},
	year = {1992}
}

@article{Roberts1999,
	author = {Roberts, J.},
	title = {Classical {$6j$}-symbols and the tetrahedron},
	journal = {Geometry \& Topology},
	volume = {3},
	pages = {21--66},
	year = {1999},
	archivePrefix = {arXiv},
	eprint = {math-ph/9812013},
	url = {https://arxiv.org/abs/math-ph/9812013}
}

@article{TeschnerVartanov2014,
	author = {Teschner, J. and Vartanov, G.},
	title = {{$6j$} Symbols for the Modular Double, Quantum Hyperbolic Geometry, and Supersymmetric Gauge Theories},
	journal = {Letters in Mathematical Physics},
	volume = {104},
	number = {5},
	pages = {527--551},
	year = {2014},
	archivePrefix = {arXiv},
	eprint = {1202.4698}
}

@article{Livine2017,
	author = {Livine, E.},
	title = {3d Quantum Gravity: Coarse-Graining and {$q$}-Deformation},
	journal = {Annales Henri Poincar{\'e}},
	volume = {18},
	number = {4},
	pages = {1465--1491},
	year = {2017},
	archivePrefix = {arXiv},
	eprint = {1610.02716}
}

@article{MironovMorozovSleptsov2017,
	author = {Mironov, A. and Morozov, A. and Sleptsov, A.},
	title = {On {$6j$}-Symbols for Symmetric Representations of {$U_q(\mathfrak{su}_N)$}},
	journal = {JETP Letters},
	volume = {106},
	number = {10},
	pages = {630--636},
	year = {2017},
	archivePrefix = {arXiv},
	eprint = {1709.02290}
}

@article{Arnold2019,
	author = {Arnold, P.},
	title = {{Landau-Pomeranchuk-Migdal} effect in sequential bremsstrahlung: From large-{$N$} {QCD} to {$N=3$} via the {$\mathrm{SU}(N)$} analog of {Wigner} {$6$}-{$j$} symbols},
	journal = {Physical Review D},
	volume = {100},
	number = {3},
	pages = {034030},
	year = {2019},
	archivePrefix = {arXiv},
	eprint = {1904.04264}
}

@incollection{Wigner1965,
	author = {Wigner, E.},
	title = {On the Matrices Which Reduce the {Kronecker} Products of Representations of {S. R.} Groups},
	editor = {Biedenharn, L. C. and van Dam, H.},
	booktitle = {Quantum Theory of Angular Momentum: A Collection of Reprints and Original Papers},
	publisher = {Academic Press},
	address = {New York},
	pages = {87--133},
	year = {1965},
	note = {Manuscript written in 1940}
}

@article{Racah1942,
	author = {Racah, G.},
	title = {Theory of Complex Spectra. {II}},
	journal = {Physical Review},
	volume = {62},
	pages = {438--462},
	year = {1942}
}

@article{Miyagi2023,
	author = {Miyagi, T.},
	title = {{NuHamil}: A numerical code to generate nuclear two- and three-body matrix elements from chiral effective field theory},
	journal = {European Physical Journal A},
	volume = {59},
	pages = {150},
	year = {2023}
}

@article{MartynenkoUlybin2015,
	author = {Martynenko, A. and Ulybin, A.},
	title = {Hyperfine structure of muonic lithium ions},
	journal = {Journal of Samara State Technical University, Ser. Physical and Mathematical Sciences},
	volume = {19},
	number = {2},
	pages = {270--282},
	year = {2015},
	note = {In Russian}
}

@article{HouEtAl1990,
	author = {Hou, Bo-Yu and Shi, Kang-Jie and Wang, Pei and Yue, Rui-Hong},
	title = {The crossing matrices of {WZW} {$\mathrm{SU}(2)$} model and minimal models with the quantum {$6j$} symbols},
	journal = {Nuclear Physics B},
	volume = {345},
	number = {2--3},
	pages = {659--684},
	year = {1990}
}

@misc{PonsotTeschner1999,
	author = {Ponsot, B. and Teschner, J.},
	title = {{Liouville} bootstrap via harmonic analysis on a noncompact quantum group},
	howpublished = {arXiv:hep-th/9911110},
	year = {1999},
	archivePrefix = {arXiv},
	eprint = {hep-th/9911110}
}

@article{PonsotTeschner2001,
	author = {Ponsot, B. and Teschner, J.},
	title = {{Clebsch--Gordan} and {Racah--Wigner} Coefficients for a Continuous Series of Representations of {$U_q(\mathfrak{sl}(2,\mathbb{R}))$}},
	journal = {Communications in Mathematical Physics},
	volume = {224},
	pages = {613--655},
	year = {2001},
	archivePrefix = {arXiv},
	eprint = {math/0007097}
}

@article{reshetikhinturaev1990,
	author = {Reshetikhin, N. and Turaev, V.},
	title = {Ribbon graphs and their invariants derived from quantum groups},
	journal = {Communications in Mathematical Physics},
	volume = {127},
	pages = {1--26},
	year = {1990}
}

@article{ItoyamaEtAl2013,
	author = {Itoyama, H. and Mironov, A. and Morozov, A. and Morozov, An.},
	title = {Eigenvalue hypothesis for {Racah} matrices and {HOMFLY} polynomials for 3-strand knots in any symmetric and antisymmetric representations},
	journal = {International Journal of Modern Physics A},
	volume = {28},
	pages = {1340009},
	year = {2013},
	archivePrefix = {arXiv},
	eprint = {1209.6304}
}

@article{MironovMorozov2016,
	author = {Mironov, A. and Morozov, A.},
	title = {Universal {Racah} matrices and adjoint knot polynomials: Arborescent knots},
	journal = {Physics Letters B},
	volume = {755},
	pages = {47--57},
	year = {2016},
	archivePrefix = {arXiv},
	eprint = {1511.09077}
}

@article{NayakEtAl2008,
	author = {Nayak, C. and Simon, S. and Stern, A. and Freedman, M. and Das Sarma, S.},
	title = {Non-{Abelian} anyons and topological quantum computation},
	journal = {Reviews of Modern Physics},
	volume = {80},
	number = {3},
	pages = {1083--1159},
	year = {2008},
	archivePrefix = {arXiv},
	eprint = {0707.1889}
}

@article{GilsEtAl2013,
	author = {Gils, C. and Ardonne, E. and Trebst, S. and Huse, D. A. and Ludwig, A. W. W. and Troyer, M. and Wang, Z.},
	title = {Anyonic quantum spin chains: Spin-1 generalizations and topological stability},
	journal = {Physical Review B},
	volume = {87},
	pages = {235120},
	year = {2013},
	archivePrefix = {arXiv},
	eprint = {1303.4290}
}

@incollection{PonzanoRegge1968,
	author = {Ponzano, G. and Regge, T.},
	title = {Semiclassical limit of {Racah} coefficients},
	editor = {Bloch, F. and Cohen, S. G. and de-Shalit, A. and Sambursky, S. and Talmi, I.},
	booktitle = {Spectroscopic and Group Theoretical Methods in Physics: {Racah} Memorial Volume},
	publisher = {North-Holland},
	address = {Amsterdam},
	pages = {1--58},
	year = {1968}
}

@article{BarrettNaishGuzman2009,
	author = {Barrett, J. and Naish-Guzman, I.},
	title = {The {Ponzano--Regge} model},
	journal = {Classical and Quantum Gravity},
	volume = {26},
	number = {15},
	pages = {155014},
	year = {2009},
	archivePrefix = {arXiv},
	eprint = {0803.3319}
}

@article{Pachner1991,
	author = {Pachner, U.},
	title = {{P.L.} Homeomorphic Manifolds Are Equivalent by Elementary Shellings},
	journal = {European Journal of Combinatorics},
	volume = {12},
	number = {2},
	pages = {129--145},
	year = {1991}
}

@incollection{KirillovReshetikhin1989,
	author = {Kirillov, A. and Reshetikhin, N.},
	title = {Representations of the algebra {$U_q(\mathfrak{sl}(2))$}, {$q$}-orthogonal polynomials and invariants of links},
	booktitle = {Infinite-Dimensional {Lie} Algebras and Groups},
	editor = {Kac, V. G.},
	publisher = {World Scientific},
	address = {Teaneck, NJ},
	pages = {285--339},
	year = {1989}
}

@article{AlekseevMorozovSleptsov2021,
	author = {Alekseev, V. and Morozov, And. and Sleptsov, A.},
	title = {Interplay between symmetries of quantum {$6j$}-symbols and the eigenvalue hypothesis},
	journal = {Letters in Mathematical Physics},
	volume = {111},
	number = {2},
	pages = {50},
	year = {2021},
	archivePrefix = {arXiv},
	eprint = {1909.07601}
}

@article{reshetikhinturaev1991,
	title={Invariants of $3$-manifolds via link polynomials and quantum groups},
	author={N. Reshetikhin and V. Turaev},
	year={1991},
	journal={Invent. Math.}
}

@article{askey1979set,
	title={A set of orthogonal polynomials that generalize the Racah coefficients or 6-j symbols},
	author={Askey, R. and Wilson, J.},
	journal={SIAM Journal on Mathematical Analysis},
	volume={10},
	number={5},
	pages={1008--1016},
	year={1979},
	publisher={SIAM}
}

@article{rao1987racah,
	title={Racah polynomials and a three-term recurrence relation for the Racah coefficients},
	author={Rao, K. and Santhanam, T. and Gustafson, R.},
	journal={Journal of Physics A: Mathematical and General},
	volume={20},
	number={10},
	pages={3041--3045},
	year={1987}
}

@misc{NeshveyevTuset2007,
  author = {Neshveyev, Sergey and Tuset, Lars},
  title = {Notes on the {Kazhdan--Lusztig} theorem on equivalence of the
           {Drinfeld} category and the category of {$U_q\mathfrak{g}$}-modules},
  year = {2007},
  eprint = {0711.4302},
  archivePrefix = {arXiv},
  url = {https://arxiv.org/abs/0711.4302}
}

\end{document}